\documentclass[11pt]{article}

\usepackage[margin=1in]{geometry}
\usepackage{amsmath, amssymb, amsfonts, amsthm}
\usepackage{mathtools}
\usepackage{mathrsfs}
\usepackage{graphicx}
\usepackage{booktabs}
\usepackage{multirow}
\usepackage{xcolor}
\usepackage{caption}
\usepackage{subcaption}
\usepackage{algorithm}
\usepackage[noend]{algpseudocode}
\usepackage{hyperref}
\usepackage{cleveref}

\makeatletter
\newcommand{\leqnos}{\tagsleft@true\let\veqno\@@leqno}
\newcommand{\reqnos}{\tagsleft@false\let\veqno\@@eqno}
\reqnos
\makeatother

\newcommand{\argmax}{\operatornamewithlimits{argmax}}

\makeatletter
\newcommand\newtag[2]{#1\def\@currentlabel{#1}\label{#2}}
\makeatother

\theoremstyle{plain}
\newtheorem{theorem}{Theorem}[section]
\newtheorem{lemma}[theorem]{Lemma}

\newtheorem{corollary}[theorem]{Corollary}
\newtheorem{claim}[theorem]{Claim}
\newtheorem{open-problem}[theorem]{Open Problem}

\newtheorem{observation}[theorem]{Observation}

\theoremstyle{definition}
\newtheorem{definition}[theorem]{Definition}

\newtheorem{example}[theorem]{Example}

\theoremstyle{remark}
\newtheorem{remark}[theorem]{Remark}

\title{Approximability and Inapproximability of Minimum Cost Homomorphism}

\author{%
  Pavol Hell\\
  \small Simon Fraser University\\
  \small 8888 University Dr., Burnaby, BC, Canada\\
  \small \texttt{pavol@sfu.ca}
  \and
  Monaldo Mastrolilli
  \small IDSIA\\
  \small Manno-Lugano, Switzerland\\
  \small \texttt{monaldo@idsia.ch}
  \and
  Mayssam Nevisi\\
  \small Microsoft\\
  \small Vancouver, Canada\\
  \small \texttt{mayssam@gmail.com}
  \and
  Arash Rafiey\\
  \small Indiana State University\\
  \small Terre Haute, Indiana, IN 47809, USA\\
  \small \texttt{arash.rafiey@indstate.edu}
}

\date{}

\begin{document}

\maketitle

\begin{abstract}
We investigate the approximability of the minimum-cost homomorphism
problem to a fixed target graph $H$, denoted $\textsc{MinHOM}(H)$.
For bipartite targets, we show that $\textsc{MinHOM}(H)$ admits a
polynomial-time constant-factor approximation if $H$ is a
co-circular-arc bigraph. For other bipartite targets, the problem is
known to be inapproximable unless $\mathrm{P}=\mathrm{NP}$.
We characterize co-circular-arc bigraphs by the existence of a
bipartite min-ordering and obtain our approximation algorithm by
derandomizing a two-phase randomized scheme.

For connected bi-arc graphs with at least one loop, we characterize
the existence of a min-ordering by two forbidden induced subgraphs.
Assuming $\mathrm{P}\ne\mathrm{NP}$ and the Unique Games Conjecture,
we show that for a connected target $H$ with at least one loop,
$\textsc{MinHOM}(H)$ admits a polynomial-time constant-factor
approximation if and only if $H$ admits a min-ordering.

Finally, if $H$ has a connected component that is neither a reflexive
proper interval graph nor an irreflexive proper interval bigraph,
then approximating $\textsc{MinHOM}(H)$ within a factor of $1.108$
is NP-hard, and approximating it within a factor of $1.199$ is UG-hard.

\medskip
\noindent\textbf{Keywords:} Minimum Cost Homomorphism, Approximation Algorithm, Bi-arc graph, Min ordering
\end{abstract}

\section{Introduction}

We study the approximability of the minimum cost homomorphism problem, introduced below.
A $c$-{\em approximation algorithm} produces a solution of cost at most $c$ times the minimum
cost. A {\em constant ratio} approximation algorithm is a $c$-approximation algorithm for some constant $c$.
When we say a problem has a $c$-approximation algorithm, we mean a polynomial-time algorithm.
We say that a problem is {\em not approximable} if there is no polynomial-time approximation
algorithm with a multiplicative guarantee unless $P=NP$.

The minimum cost homomorphism problem, MinHOM, was introduced in \cite{lora}. It consists of minimizing
a certain cost function over all homomorphisms from an input graph $G$ to a fixed graph $H$. This
offers a natural and practical way to model many optimization problems. For instance, in \cite{lora}
it was used to model a problem of minimizing the cost of a repair and maintenance schedule for
large machinery.

Certain MinHOM problems have polynomial-time algorithms \cite{latin,mincostungraph,lora}, but most are NP-hard. Therefore we investigate
the approximability of these problems. Note that we approximate the cost over real homomorphisms,
rather than approximating the maximum weight of satisfied constraints, as in, say, MAXSAT.

We call a graph {\em reflexive} if every vertex has a loop, and {\em irreflexive} if no vertex has
a loop. An {\em interval graph} is a graph that is the intersection graph of a family of real intervals,
and a {\em circular arc graph} is a graph that is the intersection graph of a family of arcs on a
circle. We interpret the concept of an intersection graph literally, thus any intersection graph is
automatically reflexive, since a set always intersects itself. A bipartite graph whose complement
is a circular arc graph, will be called a {\em co-circular arc bigraph}. When forming the complement,
we take all edges that were not in the graph, including loops and edges between vertices in the
same color. In general, the word {\em bigraph} will be reserved for a bipartite graph with a fixed
bipartition of vertices; we shall refer to {\em white} and {\em black} vertices to reflect this fixed
bipartition. Bigraphs can be conveniently viewed as directed bipartite graphs with all edges
oriented from the white to the black vertices. Thus, by definition, interval graphs are reflexive,
and co-circular arc bigraphs are irreflexive. Despite the apparent differences in their definition,
these two graph classes exhibit certain natural similarities \cite{fh,list-circular-1999}.
There is also a concept of an {\em interval bigraph} $H$, which is defined for two families of real
intervals, one family for the white vertices and one family for the black vertices: a white vertex
is adjacent to a black vertex if and only if their corresponding intervals intersect. Interval bigraphs, have been studied in \cite{conjing,haiko,arash_jgt}.

A reflexive graph is a {\em proper interval graph} if it is an interval graph in which the defining
family of real intervals can be chosen to be inclusion-free. A bigraph is a {\em proper interval
bigraph} if it is an interval bigraph in which the defining two families of real intervals can be
chosen to be inclusion-free. It turns out \cite{conjing} that proper interval bigraphs are a subclass of co-circular arc bigraphs.

A {\em homomorphism} of a graph $G$ to a graph $H$ is a mapping $f : V(G) \rightarrow V(H)$
such that for any edge $xy$ of $G$ the pair $f(x)f(y)$ is an edge of $H$.

Let $H$ be a fixed graph.
The {\em list homomorphism problem} to $H$, denoted LHOM($H$), seeks, for a given input graph
$G$ and lists $L(x) \subseteq V(H), x \in V(G)$, a homomorphism $f$ of $G$ to $H$ such that $f(x) \in L(x)$
for all $x \in V(G)$. It was proved in \cite{list-circular-1999} that for irreflexive graphs, the problem
LHOM($H$) is polynomial-time solvable if $H$ is a co-circular arc bigraph, and is NP-complete otherwise.
It was shown in \cite{fh} that for reflexive graphs $H$, the problem LHOM($H$) is polynomial-time
solvable if $H$ is an interval graph, and is NP-complete otherwise.

The {\em minimum cost homomorphism problem} to $H$, denoted MinHOM($H$), seeks,
for a given input graph $G$ and {\em non-negative} vertex-mapping costs $c(x,u), x \in V(G), u \in V(H)$,
a homomorphism $f$ of $G$ to $H$ that minimizes total cost $\sum\limits_{\small x \in V(G)} c(x,f(x))$.

As mentioned above the MinHOM problem offers a natural and practical way to model and generalizes many optimization problems.

\begin{example}[\textsc{Vertex Cover}]
\label{exm:vc}
This problem can be seen as MinHOM($H$) where $V(H)=\{a,b\}$, $E(H)=\{aa,ab\}$,
and $c(u,a)=1$, $c(u,b)=0$ for every vertex $u \in G$.
\end{example}

\begin{example}[\textsc{Chromatic Sum}]
In this problem, we are given a graph $G$, and the objective is to find a proper coloring of $G$ with colors $\{1,\dots,k\}$ with \emph{minimum color sum}. This can be seen as MinHOM where $H$ is a clique of size $k$ with $V(H)=\{1,\dots,k\}$ and the cost function is defined as $c(u,i)=i$. The \textsc{Chromatic Sum} problem appears in many applications such as resource allocation problems~\cite{bar1998chromatic}.
\end{example}

\begin{example}
List homomorphism \textsf{LHOM($H$)}, seeks, for a given input digraph
$D$ and lists $L(x) \subseteq V(H), x \in D$, a homomorphism $f$ from $D$ to $H$ such that $f(x) \in L(x)$ for all $x \in D$. This is equivalent to MinHOM($H$) (with total cost zero) with $c(u,i)=0$ if $i \in L(u)$, otherwise, $c(u,i)=1$.
\end{example}

\begin{example}[Multiway Cut]
Let $G$ be an undirected graph with nonnegative edge weights $w(e)$
and distinct terminals $s_1,\ldots,s_k$. The goal is to partition
$V(G)$ into $k$ parts, with $s_i$ in part $i$, so as to minimize
the total weight of edges joining different parts.
Let $A=\{a_1,\ldots,a_k\}$ and $B=\{b_{ij}:1\le i<j\le k\}$.
The target $H_k$ has vertex set $A\cup B$ and edge set
\[
  \{a_i a_i:1\le i\le k\}
  \;\cup\;
  \{a_i b_{ij},a_j b_{ij}:1\le i<j\le k\}.
\]
Obtain $G'$ from $G$ by replacing each edge $e=uv$ with a path
$u,x_e,v$ through a new subdivision vertex $x_e$. Set
$M=1+\sum_{e\in E(G)}w(e)$. At terminal $s_i$, give $a_i$ cost $0$
and every other label cost $M$. At each original nonterminal vertex,
give all labels in $A$ cost $0$ and all labels in $B$ cost $M$.
At $x_e$, give all labels in $A$ cost $0$ and all labels in $B$
cost $w(e)$.

Any terminal-respecting partition maps each original vertex in part
$i$ to $a_i$. If the endpoints of $e$ are in the same part $i$, map
$x_e$ to $a_i$. If they are in different parts $i$ and $j$, with
$i<j$, map $x_e$ to $b_{ij}$. This gives a homomorphism of cost equal
to the cut weight and at most $\sum_e w(e)<M$.
Consequently, an optimal homomorphism respects the original vertex
labels and the terminal pins. Its labels on the original vertices
define a terminal-respecting partition. For each edge joining
different parts $i<j$, the only common neighbor of $a_i$ and $a_j$
is $b_{ij}$, so its subdivision vertex contributes $w(e)$.
The partition therefore has cut weight at most the homomorphism
cost, proving equality of the two optima.
\end{example}

\begin{example}[\textsf{Odd Cycle Transversal (OCT)}]\label{odd-cycle}
Given a graph $G$, the goal is to delete the minimum number of vertices so that the remaining graph becomes bipartite.
Let $H$ be a graph with vertex set $\{a,b,d\}$ and edge set $\{ab,ad,bd,dd\}$.
Then the \textsf{OCT} problem on $G$ can be expressed as finding a homomorphism from $G$ to $H$ that minimizes the total cost, where the cost function is defined as $c(u,a) = c(u,b) = 0$ and $c(u,d) = 1$ for every vertex $u \in V(G)$.
Intuitively, vertices of $G$ mapped to $d$ correspond exactly to those that must be removed to make $G$ bipartite.
\end{example}

\begin{example}[Min-Ones for 3LIN]
Given a system of equations $x_i\oplus x_j\oplus x_\ell=b$ over
$\{0,1\}$, where $b\in\{0,1\}$, the goal is to satisfy every
equation while minimizing the number of variables assigned $1$.
This is an instance of the relational generalization of
\textsc{MinHOM}, called \textsc{MinCostCSP}. Use the domain $\{0,1\}$
with two ternary relations
\[
  R_b=\{(p,q,r)\in\{0,1\}^3:p\oplus q\oplus r=b\},
  \qquad b\in\{0,1\}.
\]
Represent each input equation by the constraint $R_b(x_i,x_j,x_\ell)$
with its specified right-hand side $b$. For each variable $x$, set
$c(x,0)=0$ and $c(x,1)=1$. Feasible assignments are exactly the
solutions of the system, and their cost is the number of ones.
\end{example}

The MinHOM problem generalizes many other problems such as \textsc{(Weighted)} \textsc{Min Sol}~\cite{jonsson2008introduction,uppman2013complexity}, a large class of bounded
integer linear programs, retraction problems~\cite{feder2010retractions}, \textsc{Minimum Sum Coloring}~\cite{bar1998chromatic,giaro200227,kubicka1989introduction}, and various optimum cost chromatic partition
problems~\cite{halld,jansen,jiang,kroon}.

The complexity of MinHOM($H$) for graphs and digraphs have been well-understood \cite{mincostungraph,hell2012dichotomy}. It was proved in \cite{mincostungraph} that for irreflexive graphs, the problem MinHOM($H$) is
polynomial-time solvable if $H$ is a proper interval bigraph, and it is NP-complete otherwise.
It was also shown there that for reflexive graphs $H$, the problem MinHOM($H$) is polynomial
time solvable if $H$ is a proper interval graph, and it is NP-complete otherwise.

In \cite{approximation-2011}, the authors have shown that MinHOM($H$) is not approximable if LHOM($H$) is NP-complete.
and gave a randomized 2-approximation
algorithms for MinHOM($H$) for a certain subclass of co-circular arc bigraphs $H$. The authors have
asked for the exact complexity classification for these problems. We answer the question by showing
that the problem MinHOM($H$) in fact has a $|V(H)|$-approximation algorithm for {\bf all} co-circular
arc bigraphs $H$. Thus for an irreflexive graph $H$ the problem MinHOM($H$) has a constant ratio
approximation algorithm if $H$ is a co-circular arc bigraph, and is not approximable otherwise. We
also prove that for a reflexive graph $H$ the problem MinHOM($H$) has a constant ratio approximation
algorithm if $H$ is an interval graph, and is not approximable otherwise.
We use the method of randomized
rounding, a novel technique of randomized shifting, and then a simple derandomization.

A conservative \emph{majority} polymorphism $\mu$ of $H$ is a ternary function such that for all $x,y,z \in H$, $\mu(x,y,z) \in \{x,y,z\}$, if $xx',yy',zz'$ are edges of $H$ then $\mu(x,y,z)\mu(x',y',z') \in E(H)$, and $\mu(x,x,y)=\mu(x,y,x)=\mu(y,x,x)=x$ for all $x,y\in V(H)$.

A {\em min ordering} of a graph $H$ is an ordering of its vertices $a_1, a_2, \dots, a_n$, so that
the existence of the edges $a_ia_j, a_{i'}a_{j'}$ with $i < i'$ and $j' < j$ implies the existence of the edge
$a_ia_{j'}$. A {\em min-max ordering} of a graph $H$ is an ordering of its vertices $a_1, a_2, \dots,
a_n$, so that the existence of the edges $a_ia_j, a_{i'}a_{j'}$ with $i < i'$ and $j' < j$ implies the existence
of the edges $a_ia_{j'}, a_{i'}a_j$. For bigraphs (bipartite graphs, i.e. $K_2$) it is more convenient to speak of two orderings, and
we define a {\em min ordering} of a bigraph $H$ to be an ordering $a_1, a_2, \dots, a_p$ of the
white vertices and an ordering $b_1, b_2, \dots, b_q$ of the black vertices, so that the existence
of the edges $a_ib_j, a_{i'}b_{j'}$ with $i < i', j' < j$ implies the existence of the edge $a_ib_{j'}$; and
a {\em min-max ordering} of a bigraph $H$ to be an ordering of $a_1, a_2, \dots, a_p$ of the white
vertices and an ordering $b_1, b_2, \dots, b_q$ of the black vertices, so that the existence of the
edges $a_ib_j, a_{i'}b_{j'}$ with $i < i', j' < j$ implies the existence of the edges $a_ib_{j'}, a_{i'}b_j$.
(Both are instances of a general definition of min ordering for directed graphs \cite{hell2011dichotomy}.)

In Section 2 we prove that co-circular arc bigraphs are precisely the bigraphs that admit a min
ordering. In the realm of reflexive graphs, such a result is known about the class of interval
graphs (they are precisely the reflexive graphs that admit a min ordering) \cite{hombook}.

\paragraph{Approximability results.}
Section~3 gives a $\lvert V(H)\rvert$-approximation algorithm for
$\textsc{MinHOM}(H)$ when the bigraph $H$ admits a bipartite
min-ordering. For other bigraphs, the problem is inapproximable
unless $\mathrm{P}=\mathrm{NP}$.

Section~4 gives the same approximation guarantee for any graph $H$
that admits a min-ordering. For connected bi-arc graphs with at least
one loop, we show that a min-ordering exists exactly when $H$ contains
neither $F_1$ nor $F_2$ as an induced subgraph. Both obstructions have
vertex set $\{a,b,d\}$, with $E(F_1)=\{ab,ad,dd\}$ and
$E(F_2)=\{ab,ad,bd,dd\}$. For connected targets with a loop, the
non-bi-arc case is inapproximable unless $\mathrm{P}=\mathrm{NP}$.
Under the Unique Games Conjecture, an induced copy of either
$F_1$ or $F_2$ rules out a polynomial-time constant-factor approximation.

We obtain the following dichotomy for connected targets. Assuming
$\mathrm{P}\ne\mathrm{NP}$, an irreflexive target $H$ admits a
polynomial-time constant-factor approximation for $\textsc{MinHOM}(H)$
exactly when $H$ is bipartite and admits a bipartite min-ordering.
Assuming also the Unique Games Conjecture, a target $H$ with at least
one loop admits such an approximation exactly when $H$ admits a
min-ordering.

\paragraph{Related work on \textsc{MinCostCSP}.}
For an undirected graph $H$, $\textsc{MinHOM}(H)$ is the special case
of $\textsc{MinCostCSP}$ with the symmetric edge relation of $H$ as
the single constraint relation. DeHaan, Huang, and Lee~\cite[Theorem~26]{DeHaanHuangLee2025}
show that constant-factor approximability requires a conservative
near-unanimity polymorphism unless $\mathrm{P}=\mathrm{NP}$.
Kozik and \v{Z}ivn\'y~\cite[Theorems~1.1 and~3.2]{KozikZivny2026}
give a dichotomy for finite relational structures admitting a
conservative majority polymorphism. Their criterion uses arc
consistency and cycle consistency. In the positive case, they give
a randomized polynomial-time constant-factor approximation. In the
hardness case, they give a reduction from a fixed-alphabet cyclic
Unique Games deletion problem, yielding hardness under the Unique
Games Conjecture.

\paragraph{Inapproximability results.}
As pointed out, the MinHOM($H$)
is not approximable if LHOM($H$) is not polynomial-time solvable. This rules out the possibility of having an approximation algorithm for graphs that are not bi-arc. We consider a much bigger class of graphs than bi-arc graphs and present inapproximability results for them. That is the class of graphs for which MinHOM is NP-complete. This class of graphs has been characterized in \cite{mincostungraph} and are known as graphs that do not admit a \emph{min-max ordering}. The obstructions for min-max ordering for graphs and digraphs have been provided in \cite{monoton-proper}. This characterization was used to show the NP-completeness of MinHOM together with the NP-completeness of the maximum independent set problem \cite{hell2012dichotomy}. However, in this paper, we must develop an array of approximation-preserving reductions to obtain our inapproximability results.

\section{Co-circular bigraphs and min ordering}

A reflexive graph has a min ordering if and only if it is an interval graph \cite{hombook}.
In this section we prove a similar result about bigraphs. Two auxiliary concepts
from \cite{list-circular-1999,interval-2010} are introduced first.

An {\em edge asteroid} of a bigraph $H$ consists of $2k+1$ disjoint edges $a_0b_0,a_1b_1,\dots, a_{2k}b_{2k}$ such that each two edges $a_ib_i,a_{i+1}b_{i+1}$ are joined by a path
containing both endpoints of each of \(a_i b_i\) and \(a_{i+1}b_{i+1}\) and avoids the neighbors of both endpoints of \(a_{i+k+1}b_{i+k+1}\) (with subscript addition taken modulo $2k + 1$).

An {\em invertible pair} in a bigraph $H$ is a pair of distinct white (black) vertices $a, a'$ and two pairs
of walks $P: a=v_1, v_2, \dots, v_k = a'$ and $Q: a' = v'_1, v'_2, \dots, v'_k = a$, together with walks
$P': a' = w_1, w_2, \dots, w_m = a$ and $Q': a = w'_1, w'_2, \dots, w'_m = a'$ such that
$v_i$ is not adjacent to $v'_{i+1}$ for all $i =1, 2, \dots, k-1$ and $w_j$ is not adjacent
to $w'_{j+1}$ for all $j = 1, 2, \dots, m-1$.

\begin{theorem}\label{mino}
A bigraph $H$ is a co-circular arc graph if and only if it admits a min ordering.
\end{theorem}

\begin{proof}
Consider the following statements for a bigraph $H$:

1. $H$ has no induced cycles of length at least six and no edge asteroids

2. $H$ is a co-circular-arc graph and it admits a conservative majority.

3. $H$ has a min ordering

4. $H$ has no invertible pairs

$1 \Rightarrow 2$ is proved in \cite{list-circular-1999,bi-arc}.

$2 \Rightarrow 3$ is seen as follows:
Suppose $H$ is a co-circular arc bigraph; thus the complement $\overline{H}$ is a circular
arc graph that can be covered by two cliques. It is known for such graphs that there exist
two points, the {\em north pole} and the {\em south pole}, on the circle, so that the white
vertices $u$ of $H$ correspond to arcs $A_u$ containing the north pole but not the south
pole, and the black vertices $v$ of $H$ correspond to arcs $A_v$ containing the south pole
but not the north pole. We now define a min ordering of $H$ as follows. The white vertices
are ordered according to the clockwise order of the corresponding clockwise extremes, i.e.,
$u$ comes before $u'$ if the clockwise end of $A_u$ precedes the clockwise end of $A_{u'}$.
The same definition, applied to the black vertices $v$ and arcs $A_v$, gives an ordering of
the black vertices of $H$. It is now easy to see from the definitions that if $uv, u'v'$ are edges
of $H$ with $u < u'$ and $v > v'$, then $A_u$ and $A_{v'}$ must be disjoint, and so $uv'$
is an edge of $H$.

$3 \Rightarrow 4$ is easy to see from the definitions (see, for instance \cite{interval-2010}).

$4 \Rightarrow 1$ is checked as follows:
First we show that $H$ does not contains as induced even cycle $C$ of length at least six.
Suppose that $H$ contains an induced cycle
$C=a_1,b_1,a_2,b_2,\ldots,a_k,b_k,a_1$ with $k\ge 3$.
Consider the walks $P: a_1,b_1,a_2,
\underbrace{b_2,a_2,\ldots,b_2,a_2}_{k-2\ \text{copies of }(b_2,a_2)}$, and $Q :a_2,b_2,a_3,b_3,\ldots,a_k,b_k,a_1$. Both walks have length $2k-2$. At the first two steps, the pairs
formed by the current vertex of $P$ and the next vertex of $Q$
are $a_1b_2$ and $b_1a_3$. At the remaining steps, these pairs
have the form $a_2b_j$ with $3\le j\le k$, or $b_2a_j$ with
$j=1$ or $4\le j\le k$. Since $C$ is induced, all these pairs
are nonedges of $H$.
Apply the reflection of $C$ that fixes $b_1$ and exchanges $a_1$
and $a_2$ to both walks. The resulting walks $P'$ and $Q'$ go
from $a_2$ to $a_1$ and from $a_1$ to $a_2$, respectively, and
satisfy the same avoidance condition. Thus $(a_1,a_2)$ is an
invertible pair, contradicting (4).

In an edge-asteroid
$a_0b_0, \dots, a_{2k}b_{2k}$ as defined above, it is easy to see that, say, $a_0,a_{k+1}$ is
an invertible pair. Indeed, there is, for any $i$, a walk from $a_i$ to $a_{i+1}$ that has no
edges to the walk $a_{i+k+1}, b_{i+k+1}, a_{i+k+1}, b_{i+k+1}, \dots, a_{i+k+1}$ of the same length.
Similarly, a walk $a_{i+1}, b_{i+1},$ $a_{i+1},$ $b_{i+1}, \dots, a_{i+1}$ has no edges to a
walk from $a_{i+k+1}$ to $a_{i+k+2}$ implied by the definition of an edge-asteroid.
By composing such walks we see that $a_0,a_{k+1}$ is an invertible pair (here subscript addition taken modulo $2k + 1$).
\end{proof}

We note that it can be decided in time polynomial in the size of $H$, whether a graph
$H$ is a (co-)circular arc bigraph \cite{ross}.

\section{Approximation of MinHOM for bipartite graphs}

In this section we describe our approximation algorithm for MinHOM($H$) in the case the fixed bigraph
$H$ has a min ordering, i.e., is a co-circular arc bigraph, cf. Theorem \ref{mino}. We recall that if
$H$ is not a co-circular arc bigraph, then the list homomorphism problem LHOM($H$) is
NP-complete \cite{list-circular-1999}, and this implies that MinHOM($H$) is not approximable
for such graphs $H$ \cite{approximation-2011}. By Theorem \ref{mino} we conclude the following.

\begin{theorem}\label{cas}
If a bigraph $H$ has no min ordering, then MinHOM$(H)$ is not approximable.
\end{theorem}

Our main result is the following converse: if $H$ has a min ordering (is a co-circular arc bigraph),
then there exists a constant ratio approximation algorithm (since $H$ is fixed, $|V(H)|$ is a constant.).

\begin{theorem}\label{tm:min-ordering-bipartite}
If $H$ is a bigraph that admits a min ordering, then MinHOM($H$) has a $|V(H)|$-approximation algorithm.
\end{theorem}

The finite input costs $c(u,h)$ are nonnegative rationals encoded in
binary. The notation $c(u,h)=+\infty$ declares $(u,h)$ forbidden.
We seek a homomorphism using only permitted pairs.

Because $H$ is bipartite, any homomorphism to $H$ pulls back its
bipartition. Thus we report infeasibility if an input component is
nonbipartite, including any component with a loop. For an isolated input
vertex, use a cheapest permitted label in $H$, or report infeasibility
if none exists. For each input component with an edge, its image must
lie in a single target component with an edge. Test each such component
of $H$ and both bipartition orientations, discarding candidates with an
infeasible LP. Keep the cheapest output for the input component, or
report infeasibility if no candidate yields an output. The min-ordering
restricts to each target component. Since costs add over input components
and each target component has at most $|V(H)|$ vertices, the componentwise
solutions give the stated approximation factor. The empty input has the
empty solution of cost zero. For the rest of this section, write $G,H$
for one such pair of connected components with edges and fix the
bipartition orientation.

\paragraph{It is enough to solve for one min ordering for $H$.}
Suppose $H$ has a min ordering with the white vertices ordered $a_1, a_2, \cdots,a_p$, and
the black vertices ordered $b_1, b_2, \cdots, b_q$.

For every $1 \le i \le p$, let $r(i)$ be the first subscript that $a_ib_{r(i)}$ is an edge of $H$. For every $1 \le i \le q$, let $\ell(i)$ be the first subscript that $a_{\ell(i)}b_i$ is an edge of $H$.

\begin{definition}[$H'$ and $E'$ construction]\label{max-edge}
Let $E'$ denote the set of all pairs $a_ib_j$ such
that $a_ib_j$ is not an edge of $H$, but there is an edge $a_ib_{j'}$ of $H$ with $j' < j$ and an edge $a_{i'}b_j$
of $H$ with $i' < i$ (missing max-edge). Define $H'$ to be the graph with vertex set $V(H)$ and edge set
$E(H) \cup E'$. (Note that $E(H)$ and $E'$ are disjoint sets.)
\end{definition}

\begin{observation}
\label{observation-1}
The ordering $a_1, a_2, \cdots, a_p$, and $b_1, b_2, \cdots, b_q$ is a min-max ordering of $H'$.
\end{observation}

\begin{proof}
We show that for every pair of edges $e=a_ib_{j'}$ and $e'=a_{i'}b_j$ in $E(H) \cup E'$, with $i'<i$ and $j'<j$,
both $f=a_ib_j$ and $f'=a_{i'}b_{j'}$ are in $E(H) \cup E'$.
If both $e$ and $e'$ are in $E(H)$, $f \in E(H) \cup E'$ and $f' \in E(H)$.
If exactly one of the edges is in $E'$, assume by symmetry that it is $e$. There is a vertex $b_{j''}$ with $a_ib_{j''} \in E(H)$ and $j'' < j'$,
and a vertex $a_{i''}$ with $a_{i''}b_{j'} \in E(H)$ and $i'' < i$. Now, $a_{i'}b_j$ and $a_ib_{j''}$ are both
in $E(H)$, so $f \in E(H) \cup E'$. We may assume that $i'' \neq i'$, otherwise $f' = a_{i''} b_{j'} \in E(H)$. If
$i'' < i'$, the min-ordering property gives $a_{i'}b_{j''}\in E(H)$, and together with $a_{i''}b_{j'}$ this gives $f'\in E(H)\cup E'$.
If $i'' > i'$, applying the min-ordering property to $a_{i'}b_j$ and $a_{i''}b_{j'}$ gives $f'\in E(H)$.

Now suppose both $e$ and $e'$ are in $E'$. By Definition~\ref{max-edge}, there are edges
$a_i b_r,a_h b_{j'},a_{i'}b_t,a_s b_j\in E(H)$
with $r<j'$, $h<i$, $t<j$, and $s<i'$.
Since $r<j$ and $s<i$, the edges $a_i b_r$ and $a_s b_j$
show that $f\in E(H)\cup E'$.

By the min-ordering property, the edges $a_h b_{j'}$ and
$a_s b_j$ give $a_{\min\{h,s\}}b_{j'}\in E(H)$.
Similarly, the edges $a_{i'}b_t$ and $a_i b_r$ give
$a_{i'}b_{\min\{t,r\}}\in E(H)$.
Since $\min\{h,s\}\le s<i'$ and $\min\{t,r\}\le r<j'$,
these two edges show that $f'\in E(H)\cup E'$.
\end{proof}

\begin{observation}
\label{observation-2}
Let $e=a_ib_j \in E'$. Then $a_i$ is not adjacent in $E(H)$ to any vertex after $b_j$, or $b_j$ is not adjacent in $E(H)$ to any vertex after $a_i$.
\end{observation}

\begin{proof}
This easily follows from the fact that $a_1,a_2,\dots,a_p,b_1,b_2,\dots,b_q$ is a min ordering.
\end{proof}

\paragraph{Introducing the variables.} Let $G=(U,V)$ denote the input bigraph. We seek a homomorphism $f$ that maps $U$ to $\{a_1,a_2,\dots,a_p\}$ and $V$ to $\{b_1,b_2,\dots,b_q\}$.

For every vertex $u \in U$, and every $a_i$, define the variable $x_{u,a_i}$, and for every $v \in V$ and $b_j$, define the variable $x_{v,b_j}$.

\paragraph{System of linear equations $S$.}
Having defined the variables $x_{u,a_i},x_{v,b_j}$, we introduce the linear program $\mathcal{S}$ shown in Table~\ref{tab:bipartite} that formulates MinHOM($H$). The intuition is if variable $x_{u,a_i}=1$ and $x_{u,a_{i+1}}=0$, then we map $u$ to $a_i$. Thus, we add constraint (C3) that has inequalities $x_{u,a_{i+1}} \le x_{u,a_i}$ and $x_{v,b_{j+1}} \le x_{v,b_j}$. Now, from constraint (C3) and the min ordering, we add constraint (C4). Constraints (C5,C6) are the most important constraints capturing the min ordering property. Using Observation \ref{observation-2}, constraint (C7,C8) are added to make sure that if we map $u \in U$ ($v \in V$) to $a_i$ ($b_j$) then the neighbor of $u$ ($v$), say $v$ ($u$) is mapped to a neighbor of $a_i$ ($b_j$).

Constraint (C9) sets the label mass to zero at each forbidden pair.
In the objective, use the finite coefficient $\widehat c(u,h)=c(u,h)$
for permitted pairs and $\widehat c(u,h)=0$ for forbidden pairs,
equivalently omitting the forbidden pairs from the objective.

\begin{table}[ht]
    \centering
    \begin{tabular}{l p{6cm} r}
    \toprule
    \multicolumn{3}{l}{$\texttt{Minimize} \sum\limits_{u \in U,i\in[p]} \widehat c(u,a_i)(x_{u,a_i}-x_{u,a_{i+1}})+ \sum\limits_{v \in V,j\in[q]} \widehat c(v,b_j)(x_{v,b_j}-x_{v,b_{j+1}})$} \\
        \texttt{Subject to:} & & \\
        $0 \leq x_{u,a_i},x_{v,b_j} \le 1$ & $\forall u \in U, v \in V, i \in[p], j \in [q]$ & (C1)\\
       $x_{u,a_1}=x_{v,b_1}=1$ and $x_{u,a_{p+1}} = x_{v,b_{q+1}}= 0$ & & (C2) \\
       $x_{u,a_{i+1}} \leq x_{u,a_i}$ and $x_{v,b_{j+1}} \leq x_{v,b_j}$ & $\forall u \in U, v \in V, i \in[p], j \in [q]$ & (C3)\\
       $x_{u,a_i} \leq x_{v,b_{r(i)}}$ and $x_{v,b_j} \leq x_{u,a_{\ell(j)}}$ & $\forall uv \in E(G), i\in[p], j\in[q]$ & (C4) \\
       $x_{v,b_j} \leq x_{u,a_s} +\sum\limits_{\substack{a_tb_j \in E(H), t<i}}(x_{u,a_t}-x_{u,a_{t+1}})$ & $\forall uv\in E(G), a_ib_j\in E'$, if $a_s$ the first neighbor of $b_j$ after $a_i$ exists & (C5)\\
       $x_{u,a_i} \leq x_{v,b_s}+ \sum\limits_{\substack{a_ib_t\in E(H), t<j}}(x_{v,b_t}-x_{v,b_{t+1}})$ & $\forall uv\in E(G), a_ib_j\in E'$, if $b_s$ the first neighbor of $a_i$ after $b_j$ exists & (C6)\\
        $x_{u,a_i}-x_{u,a_{i+1}} \le \sum\limits_{\substack{a_ib_t \in E(H), t<j}}(x_{v,b_t}-x_{v,b_{t+1}})$ & $\forall uv \in E(G)$, $a_ib_j \in E'$, and $a_i$ has no neighbor after $b_j$ & (C7) \\
       $x_{v,b_j}-x_{v,b_{j+1}} \le \sum\limits_{\substack{a_tb_j \in E(H), t<i}}(x_{u,a_t}-x_{u,a_{t+1}})$ & $\forall uv \in E(G)$, $a_ib_j \in E'$, and $b_j$ has no neighbor after $a_i$ & (C8)\\
       $x_{u,a_i}=x_{u,a_{i+1}}$ & for each forbidden pair $(u,a_i)$ & (C9)\\
       $x_{v,b_j}=x_{v,b_{j+1}}$ & for each forbidden pair $(v,b_j)$ & \\
       \bottomrule
    \end{tabular}
    \caption{Linear program $\mathcal{S}$}
    \label{tab:bipartite}
\end{table}

\begin{lemma}\label{one-to-one-ex}
If $H$ admits a min-ordering, then there is a one-to-one correspondence
between side-preserving homomorphisms of $G$ to $H$ using only permitted
pairs and the integer solutions of $\mathcal{S}$.
\end{lemma}

\begin{proof}
Suppose $f$ is a side-preserving homomorphism from $G$ to $H$ using
only permitted pairs.
If $f(u)=a_i$, set $x_{u,a_j}=1$ for $j\le i$ and $x_{u,a_j}=0$ for $j>i$. Define the tails on the $b$-side in the same way. This satisfies (C1)--(C3) and (C9), since only the chosen label has nonzero mass at each vertex.
For (C4), let $uv\in E(G)$ with $f(u)=a_h$ and $f(v)=b_k$. If $i\le h$, the min-ordering property applied to $a_i b_{r(i)}$ and $a_h b_k$ gives $r(i)\le k$ by the definition of $r(i)$, so $x_{v,b_{r(i)}}=1$. If $i>h$, the left-hand side is zero. The other inequality is symmetric.
For (C7), the only nonzero left-hand side occurs when $f(u)=a_i$. Since $a_ib_j\in E'$ and $a_i$ has no neighbor after $b_j$, the label of $v$ must be a neighbor of $a_i$ before $b_j$. Its term in the sum equals $1$. The proof for (C8) is symmetric.

We show that (C5) holds. Fix $uv\in E(G)$ and $a_i b_j\in E'$
for which $b_j$ has a neighbor after $a_i$, and let $a_s$ be its
first such neighbor. Let $f(u)=a_h$ and $f(v)=b_k$.
If $k<j$, then $x_{v,b_j}=0$. If $h\ge s$, then $x_{u,a_s}=1$.
In either case, (C5) holds.

We may therefore assume $k\ge j$ and $h<s$. Applying the
min-ordering property to $a_h b_k$ and $a_s b_j$ gives
$a_h b_j\in E(H)$. Since $a_s$ is the first neighbor of $b_j$
after $a_i$, and $a_i b_j\in E'$, we must have $h<i$.
Thus the term at $t=h$ in the sum in (C5) equals
$x_{u,a_h}-x_{u,a_{h+1}}=1$, so (C5) holds.
The proof of (C6) is symmetric.

Conversely, from an integer solution for $\mathcal{S}$, we define a mapping $f$ from $G$ to $H$ as follows. For every $u \in U$, set $f(u) = a_i$ when $i$ is the largest subscript with $x_{u,a_i} = 1$. Similarly, for every $v \in V$ set $f(v)=b_j$ when $j$ is the largest subscript with $x_{v,b_j} = 1$.
Each selected label has mass $1$, so (C9) makes it permitted.

Let $uv$ be an edge of $G$ and assume $f(u)=a_i$, $f(v)=b_j$. Note that $x_{u,a_i}-x_{u,a_{i+1}}=x_{v,b_j}-x_{v,b_{j+1}}=1$ and for all other $t$ we have $x_{v,b_t}-x_{v,b_{t+1}}=0$. If $a_ib_j$ is an edge of $H$ we are done. Suppose this is not the case. Since constraints C4 is satisfied, $a_i$ has a neighbor before $b_j$ and $b_j$ has a neighbor before $a_i$.
Thus, $a_ib_j \in E'$.
First suppose $a_i$ has no neighbor after $b_j$.
Now, $0= \sum\limits_{\substack{a_ib_t \in E(H), t <j}} (x_{v,b_t}-x_{v,b_{t+1}})$, violating constraint (C7).
Thus, assume $a_i$ has a neighbor after $b_j$. Now $x_{u,a_i}=1$, while $x_{v,b_s}=0$, and for every $t<j$, $x_{v,b_t}-x_{v,b_{t+1}}=0$, and hence, constraint (C6) is not satisfied, a contradiction.
\end{proof}

\paragraph{Overview of the rounding procedure.} Solve $\mathcal{S}$
in polynomial time. An infeasible LP rules out a permitted
side-preserving homomorphism by Lemma~\ref{one-to-one-ex}.
For a feasible LP, take an optimal rational solution of polynomial
bit length and obtain
an integer solution by a randomized procedure called {\em rounding}. We choose a uniform random variable
$X \in (0,1]$, and define the rounded values $\chi_{u,a_i} = 1$ when $x_{u,a_i} \geq X$, and $\chi_{u,a_i} = 0$
otherwise; and similarly define the rounded value $\chi_{v,b_j}$ from $x_{v,b_j}$. Now set $f_0(u)=f(u)=a_i$ where
$\chi_{u,a_i}=1$, $\chi_{u,a_{i+1}}=0$
and set $f_0(v)=f(v)=b_j$ where $\chi_{v,b_{j}}=1$, $\chi_{v,b_{j+1}}=0$.
In Lemma \ref{H'-homomorphism} we show that the mapping $f$ is a homomorphism from $G$ to $H'$. However, $f$ may not be a homomorphism from $G$ to $H$.
Now the algorithm will once more modify the solution $f$ to become a homomorphism of $G$ to
$H$ by a second randomized procedure, which we call {\em shifting}. We choose $Y\in(0,1]$ uniformly and independently of $X$.
We initialize $F(G)=\{(u,v,f_0(u),f_0(v)) \mid uv\in E(G),\, f_0(u)f_0(v)\in E'\}$ once and let $F$ be the set of target pairs appearing in these stored tuples.
While $F$ is nonempty, choose a pair $a_ib_j$ of maximum $i+j$ and process every remaining tuple $(u,v,a_i,b_j)$ with that stored pair.
For each tuple, apply the guards in Algorithm~\ref{alg:MinHom} in order, using the current label of the endpoint tested by each guard.
Remove the tuple after checking the guards, even if no shift occurs.
Remove $a_ib_j$ from $F$ once all its stored tuples have been processed.

If the left guard succeeds, consider the vertices $a_t$ with
$t<i$ and $a_tb_j\in E(H)$. This set is nonempty by Definition~\ref{max-edge}. Write the eligible indices in increasing order as $t_1<t_2<\cdots<t_k$.
The algorithm now selects one vertex from this set as follows. Let $P_{u,t} = \frac{x_{u,a_t} - x_{u, a_{t+1}}}{P_u},$
where
\[
P_u = \sum_{\substack{a_tb_j\in E(H)\\t<i}} (x_{u,a_t} - x_{u,a_{t+1}}).
\]
Then $a_{t_r}$ is selected if
$\sum_{m=1}^{r-1}P_{u,t_m}<Y\leq\sum_{m=1}^{r}P_{u,t_m}$.
Thus, a concrete $a_t$ is selected with probability $P_{u,t}$, which is proportional to the difference
of the fractional values $x_{u,a_t}-x_{u, a_{t+1}}$.

When the selected vertex is $a_t$, we shift the image of the vertex $u$ from $a_i$ to $a_t$.
The entries $\chi_{u,a_{t+1}},\dots,\chi_{u,a_i}$ are reset to $0$, keeping the other entries unchanged.
If the right guard succeeds, the corresponding sampler uses the largest initial label index $i_v$ among the neighbors of $v$ to form its eligible list.
The proof of Lemma~\ref{pr-bound} shows that after processing each tuple, every input edge whose current image is a nonedge of $H$ has its original tuple still pending.

\begin{algorithm}[ht]
\caption{Rounding the fractional values of $\mathcal{S}$} \label{alg:MinHom}
\begin{algorithmic}[1]
\Procedure{Rounding-Shifting}{$\mathcal{S}$}
\State Let $\{x_{u,a_i}\}$ and $\{x_{v,b_j}\}$ be the (fractional) values returned by solving $\mathcal{S}$
\State Sample $X\in (0,1]$ uniformly at random
\State For all $x_{u,a_i}$ : if $X \leq x_{u,a_i}$ set $\chi_{u,a_i}=1$, else set $\chi_{u,a_i}=0$\label{rounding-L}
\State For all $x_{v,b_j}$ : if $X \leq x_{v,b_j}$ set $\chi_{v,b_j}=1$, else set $\chi_{v,b_j}=0$\label{rounding-R}
\State Set $f_0(u)=f(u)=a_i$ where $\chi_{u,a_i}=1$, $\chi_{u,a_{i+1}}=0$
\State Set $f_0(v)=f(v)=b_j$ where $\chi_{v,b_{j}}=1$, $\chi_{v,b_{j+1}}=0$
\Comment{At this point $f$ is a homomorphism from $G$ to $H'$.}
\State Let $F(G)=\{(u,v,f_0(u),f_0(v)) \mid uv \in E(G), f_0(u)f_0(v) \in E'\}$.
\State Let $F \subseteq E'$ be the set of edges $a_ib_j$ with some $(u,v,a_i,b_j) \in F(G)$
\State Sample \(Y\) uniformly from \((0,1]\), independently of \(X\).
\While {$\exists$ edge $a_ib_j \in F$ with $i+j$ is maximum}
  \While{$\exists (u,v,a_i,b_j) \in F(G)$}
    \If{$a_i$ does not have a neighbor after $b_j$ and $f(u)=a_i$}
      \State \textsc{Shift-Left}$(f,u,v,a_i,b_j,Y)$ \label{call-shift-left}
    \ElsIf{$b_j$ has no neighbor after $a_i$ and $f(v)=b_j$}
      \State $i_v \gets \max\{h : z\in N(v),\ f_0(z)=a_h\}$
      \State \textsc{Shift-Right}$(f,u,v,a_{i_v},b_j,Y)$ \label{call-shift-right}
    \EndIf
    \State Remove $(u,v,a_i,b_j)$ from $F(G)$
  \EndWhile\label{euclidendwhile}
  \State Remove $a_ib_j$ from $F$
\EndWhile
\Comment{At this point $f$ is a homomorphism from $G$ to $H$.}
\State \textbf{return} $f$\Comment{$f$ is a homomorphism from $G$ to $H$.}
\EndProcedure
\end{algorithmic}
\end{algorithm}

\begin{algorithm}[ht]
\caption{Procedures \textsc{Shift-Left} and \textsc{Shift-Right}}
\label{alg:shift-left-right}
\begin{algorithmic}[1]
\Procedure{Shift-Left}{$f,u,v,a_i,b_j,Y$}
\State List the neighbors $a_{t_1},a_{t_2},\dots,a_{t_k}$ of $b_j$ in $H$ before $a_i$ in increasing order
\State Set $P_u \gets \sum_{m=1}^{k}(x_{u,a_{t_m}}-x_{u,a_{t_m+1}})$
\State Set $S_r\gets \sum_{m=1}^{r}(x_{u,a_{t_m}}-x_{u,a_{t_m+1}})/P_u$ for $r=0,\ldots,k$
\State Choose the unique $r\in\{1,\ldots,k\}$ with $S_{r-1}<Y\le S_r$
\State Set $f(u)\gets a_{t_r}$
\State Set $\chi_{u,a_\iota}=1$ for $1\le\iota\le t_r$ and $\chi_{u,a_\iota}=0$ for $t_r<\iota\le p+1$
\EndProcedure

\Procedure{Shift-Right}{$f,u,v,a_i,b_j,Y$}
\State List the neighbors $b_{t_1},b_{t_2},\dots,b_{t_k}$ of $a_i$ in $H$ before $b_j$ in increasing order
\State Set $P_v \gets \sum_{m=1}^{k}(x_{v,b_{t_m}}-x_{v,b_{t_m+1}})$
\State Set $S_r\gets \sum_{m=1}^{r}(x_{v,b_{t_m}}-x_{v,b_{t_m+1}})/P_v$ for $r=0,\ldots,k$
\State Choose the unique $r\in\{1,\ldots,k\}$ with $S_{r-1}<Y\le S_r$
\State Set $f(v)\gets b_{t_r}$
\State Set $\chi_{v,b_\iota}=1$ for $1\le\iota\le t_r$ and $\chi_{v,b_\iota}=0$ for $t_r<\iota\le q+1$
\EndProcedure
\end{algorithmic}
\end{algorithm}

\newpage
\begin{lemma}\label{H'-homomorphism}
The initial mapping $f_0$ constructed by Algorithm~\ref{alg:MinHom} is a homomorphism from $G$ to $H'$.
\end{lemma}

\begin{proof}
Consider the edge $uv \in E(G)$ and suppose $f_0(u)=a_i$ and $f_0(v)=b_j$. Thus, we have $x_{u,a_{i+1}} < X \le x_{u,a_i}$, and $x_{v,b_{j+1}}< X \le x_{v,b_j}$. Now, by constraint (C4), we have $x_{u,a_i} \le x_{v, b_{r(i)}}$, and hence
$X \le x_{v,b_{r(i)}}$. Since $x_{v,b_{j+1}} < X$, by constraint (C3), we have $r(i) \le j$. Similarly, using the same argument for $\ell(j)$, we conclude that $\ell(j) \le i$. Therefore, $a_i$ has a neighbor not after $b_j$, and $b_j$ has a neighbor not after $a_i$. Now, either $a_ib_j \in E(H)$, or by the definition of $E'$, $a_ib_j \in E'$.
\end{proof}

Let $W$ denote the value of the objective function with the fractional optimum $x_{u,a_i}, x_{v,b_j}$, and $W'$ denote the value of the
objective function with the final values $\chi_{u,a_{i}}, \chi_{v,b_{j}}$, after the rounding and all the shifting.
Also, let $W^*$ be the minimum cost of a side-preserving homomorphism
from $G$ to $H$ using only permitted pairs. By Lemma~\ref{one-to-one-ex},
$W\leq W^*$. We now show that the expected value of $W'$ is at most a
constant times $W$.

\begin{lemma}\label{pr-bound}
Given a feasible solution of $\mathcal{S}$,
Algorithm~\ref{alg:MinHom} runs in polynomial time and returns a
homomorphism $f$ from $G$ to $H$ using only permitted pairs.
For $u\in U$, $v\in V$, and labels $a_t,b_j$ we have
\begin{align}
    &\Pr\left[\chi_{u,a_t}=1, \chi_{u,a_{t+1}}=0 \text{ i.e. } f(u)=a_t\right] \leq |V(H)| (x_{u,a_t}-x_{u,a_{t+1}}) \label{eq:left-marginal}\\
    &\Pr\left[\chi_{v,b_{j}}=1, \chi_{v,b_{j+1}}=0 \text{ i.e. } f(v)=b_{j}\right] \leq |V(H)| (x_{v,b_{j}}-x_{v,b_{j+1}}) \label{eq:right-marginal}
\end{align}
\end{lemma}

\begin{proof}
Recall that the initial rounding satisfies $f_0(u)=a_i$ if $x_{u,a_{i+1}}<X\le x_{u,a_i}$ and $f_0(v)=b_j$ if $x_{v,b_{j+1}}<X\le x_{v,b_j}$. By Lemma~\ref{H'-homomorphism}, $f_0$ is a homomorphism from $G$ to $H'$.

First we verify that every sampler call has positive total mass. For a left call triggered by $(u,v,a_i,b_j)$, if $a_s$ is the first neighbor of $b_j$ after $a_i$, then (C5) gives $P_u\ge x_{v,b_j}-x_{u,a_s}>0$, since $x_{v,b_j}\ge X>x_{u,a_{i+1}}\ge x_{u,a_s}$. If there is no such neighbor, (C8) gives $P_u\ge x_{v,b_j}-x_{v,b_{j+1}}>0$.
For a right call triggered by $(u,v,a_i,b_j)$, set $I=i_v$ and choose a neighbor $z$ of $v$ with $f_0(z)=a_I$. If $I=i$, then $a_Ib_j$ is the stored nonedge. If $I>i$, the right guard makes $a_Ib_j$ a nonedge of $H$. Lemma~\ref{H'-homomorphism} then gives $a_Ib_j\in E'$. If $b_s$ is the first neighbor of $a_I$ after $b_j$, (C6) on $zv$ gives $P_v\ge x_{z,a_I}-x_{v,b_s}>0$, since $x_{z,a_I}\ge X>x_{v,b_{j+1}}\ge x_{v,b_s}$. Otherwise (C7) gives $P_v\ge x_{z,a_I}-x_{z,a_{I+1}}>0$.
Thus each call selects an eligible earlier label. Each vertex shifts at most once, since after a shift its label is strictly smaller than the original label tested by all its guards.

By (C9), a forbidden label has zero mass. Its rounding interval is
empty because its two tails are equal. If it occurs in a sampler's
list, the consecutive cumulative cutoffs are equal at that label,
so its sampling interval is empty as well. Thus all labels selected
by rounding or shifting are permitted for every $X,Y\in(0,1]$,
including the representatives used for derandomization.

\begin{claim}\label{uw-is-ok}
Let $uv,uw\in E(G)$, and suppose the stored tuple $(u,v,a_i,b_j)$ triggers a left shift of $u$ to $a_t$. If $a_if(w)\in E(H)$ immediately before this shift, then $a_tf(w)\in E(H)$ immediately afterward.
\end{claim}

\begin{proof}
Write $f(w)=b_\ell$. The left guard says that $a_i$ has no neighbor after $b_j$. Since $a_ib_j\in E'$ and $a_ib_\ell\in E(H)$, we have $\ell<j$. Applying the min-ordering property to $a_ib_\ell$ and $a_tb_j$ gives $a_tb_\ell\in E(H)$.
\end{proof}

\begin{claim}\label{uw-is-not-ok}
Let $uv,uw\in E(G)$, and suppose the stored tuple $(u,v,a_i,b_j)$ triggers a left shift of $u$ to $a_t$. At any stage after this shift, if $a_tf(w)\notin E(H)$, then the original tuple for $uw$ is still pending and $w$ will shift to a neighbor of $a_t$.
\end{claim}

\begin{proof}
Let $(u,v,a_i,b_j)$ be the stored tuple that triggers the
left shift of $u$ to $a_t$, and put $b_s=f_0(w)$. We have
$a_tb_j\in E(H)$ and $s\le j$. Indeed, if $s>j$, then
$a_ib_s\in E'$ by Lemma~\ref{H'-homomorphism} and the fact that
$a_i$ has no neighbor after $b_j$. The tuple $(u,w,a_i,b_s)$
would have been processed earlier and would already have shifted
$u$ by the left guard.

If $w$ has already shifted to $b_\ell$, then
$a_{i_w}b_\ell\in E(H)$, with $i_w\ge i>t$ and $\ell<s\le j$.
The min-ordering property gives $a_tb_\ell\in E(H)$.
Thus, if $uw$ is still bad, $w$ is still at $b_s$.
Since $a_tb_j\in E(H)$, we have $s<j$. An original edge
$a_ib_s\in E(H)$ would have been preserved by Claim~\ref{uw-is-ok}.
Thus $a_ib_s\in E'$ by Lemma~\ref{H'-homomorphism}.
Moreover, $b_s$ has no neighbor after $a_i$. If it had
such a neighbor $a_h$, the min rule applied to $a_hb_s$
and $a_tb_j$ would give $a_tb_s\in E(H)$. Since $s<j$, the
stored tuple $(u,w,a_i,b_s)$ is processed after the left shift of $u$.
Its left guard cannot succeed because $u$ has already shifted.
If the tuple had already been processed while $w$ was still at $b_s$,
its right guard would have shifted $w$. Thus the tuple is still
pending. When it is processed, it shifts $w$ if $w$ still has
label $b_s$. Whether
that tuple or another one triggers the right shift, the
chosen $b_\ell$ satisfies $\ell<s$ and
$a_{i_w}b_\ell\in E(H)$. Applying the min ordering rule to
$a_tb_j$ and $a_{i_w}b_\ell$ gives $a_tb_\ell\in E(H)$,
as required.
\end{proof}

We now verify the invariant that after processing each tuple, every input edge whose current image is a nonedge of $H$ has its original tuple still pending. Consider an edge $uv$ with original pair $(a_i,b_j)$.
If only $u$ has shifted, Claim~\ref{uw-is-not-ok} gives the invariant.
If only $v$ has shifted to $b_\ell$, its sampler gives $a_Ib_\ell\in E(H)$ with $I\ge i$ and $\ell<j$. If $a_i b_\ell$ is missing, the min rule rules out any edge $a_i b_k$ with $k\ge j$, since it would give $a_i b_\ell$. Therefore the original pair is in $E'$ by Lemma~\ref{H'-homomorphism}, and its left guard would have shifted $u$ if the original tuple had been processed.
If both endpoints have shifted, their destination edges are $a_t b_J$ and $a_I b_\ell$, where $I\ge i>t$ and $J\ge j>\ell$. The inequality $J\ge j$ follows from the maximum initial neighbor property proved in Claim~\ref{uw-is-not-ok}. The min rule gives $a_tb_\ell\in E(H)$.
If neither endpoint has shifted and $a_i b_j$ is missing, Observation~\ref{observation-2} ensures that processing its original tuple would have shifted at least one endpoint. Hence its tuple is still pending.

The invariant gives a homomorphism to $H$ when $F(G)$ is empty. Algorithm~\ref{alg:MinHom} processes each of its at most $|E(G)|$ tuples once, with polynomial work per tuple, and thus runs in polynomial time.

According to the rules of the Algorithm \ref{alg:MinHom}, vertex $u$ is mapped to $a_t$ in two cases.
The first case is where $u$ is mapped to $a_t$ by rounding, and is not shifted away. In other words, we have
$\chi_{u,a_t} = 1$ and $\chi_{u,a_{t+1}} = 0$ after rounding, and these values do not change by procedures \textsc{Shift-Left}. Hence, for this case we have:
\begin{align*}
\Pr[f_0(u)=a_t,\ f(u)=a_t]
\le \Pr[f_0(u)=a_t]
= \Pr[x_{u,a_{t+1}}<X\le x_{u,a_t}]
= x_{u,a_t}-x_{u,a_{t+1}}.
\end{align*}
The expected contribution of the corresponding summand in this case is at most $\widehat c(u,a_t)(x_{u,a_t}-x_{u,a_{t+1}})$.

In the second case, \textsc{Shift-Left} changes $f(u)$ from $a_i$ to $a_t$, where $t<i$. Fix a pair $(i,j)$ that can trigger such a shift. The triggering tuple $(u,v,a_i,b_j)$ has $f_0(u)=a_i$ and $f_0(v)=b_j$, with $a_ib_j\in E'$, and the left guard ensures that $a_i$ has no neighbor after $b_j$.

\begin{claim}\label{b-j+1}
If the stored tuple $(u,v,a_i,b_j)$ triggers a left shift, then every initial neighbor label of $u$ is at most $b_j$.
\end{claim}

\begin{proof}
This is the maximum initial neighbor property established in the first paragraph of the proof of Claim~\ref{uw-is-not-ok}.
\end{proof}

\noindent By Claim~\ref{b-j+1}, a left shift triggered by $(i,j)$ requires $x_{w,b_{j+1}}<X$ for every neighbor $w$ of $u$. Thus
\begin{align}
\label{eq:X-lower-bound}
    \alpha=\max\limits_{w:uw\in E(G)} x_{w,b_{j+1}} < X
\end{align}

\noindent Define event $\mathcal{A}$ as follows.
\begin{description}
    \item[Event $\mathcal{A}$:]
The fixed vertex $u$ is mapped to $a_i$ during rounding, and
the largest label among its rounded neighbors is $b_j$.
Equivalently, $\chi_{u,a_i}=1$ and $\chi_{u,a_{i+1}}=0$,
some $w\in N_G(u)$ satisfies $\chi_{w,b_j}=1$, and every
$w\in N_G(u)$ satisfies $\chi_{w,b_{j+1}}=0$.
\end{description}

Let $C=\{t\mid t<i,\ a_tb_j\in E(H)\}$ be the nonempty set of eligible destination indices.

Let $\alpha=\max_{w\in N_G(u)}x_{w,b_{j+1}}$, $\beta=\max_{w\in N_G(u)}x_{w,b_j}$, $L=\max\{x_{u,a_{i+1}},\alpha\}$, and $U=\min\{x_{u,a_i},\beta\}$.

\[
\Pr[\mathcal{A}]=\Pr[L<X\le U]=\max\{U-L,0\}.
\]
If $U\le L$, then $\Pr[\mathcal{A}]=0$ and the desired bound is immediate. In both cases below, assume $U>L$.

First suppose $b_j$ has a neighbor after $a_i$ in $H$.

\begin{align}
&\Pr\left[\mathcal{A} \right] =\Pr\left[ \exists uw\in E(G): \max \{ x_{u,a_{i+1}},\alpha \} < X \leq \min \{ x_{u,a_i},x_{w,b_j} \} \right] \\
    &\leq \min \left\{ x_{u,a_i},\beta \right\} - \max \left\{x_{u,a_{i+1}},\alpha \right\} \\
    &\leq x_{v,b_j} -x_{u,a_{i+1}} \tag{$v=\argmax\limits_{w:uw\in E(G)} x_{w,b_j}$}\\
    &\leq x_{v,b_j} - x_{u,a_s} \tag{$a_s$ is the first neighbor of $b_j$ after $a_i$, and we have $x_{u,a_s} \leq x_{u,a_{i+1}}$}\\
    & \leq \sum\limits_{t\in C } ( x_{u,a_t}- x_{u,a_{t+1}})=P_u \label{eq:left-window-c5}
\end{align}

The last inequality follows from (C5).
Now suppose $b_j$ has no neighbor after $a_i$. By (C8), every neighbor $v$ of $u$ satisfies
\begin{align}
\label{eq:difference-upper-bound}
    x_{v,b_j}- x_{v,b_{j+1}}
     \leq \sum\limits_{t\in C} (x_{u,a_t}-x_{u,a_{t+1}}) = P_u.
\end{align}

We therefore obtain:
\begin{align}
&\Pr\left[\mathcal{A} \right] =\Pr\left [L <X \le U \right]=\max\{U-L,0\}\\
    & = \Pr\left[ \exists uw\in E(G): \max \{ x_{u,a_{i+1}},\alpha \} < X \leq \min \{ x_{u,a_i},x_{w,b_j} \} \right] \\
    &\leq \min \left\{ x_{u,a_i},\beta \right\} - \max \left\{x_{u,a_{i+1}},\alpha \right\} \\
    &\leq x_{v,b_j} -\alpha \tag{$v=\argmax\limits_{w:uw\in E(G)} x_{w,b_j}$}\\
     & \leq x_{v,b_{j+1}}+P_u- \alpha \tag{by \eqref{eq:difference-upper-bound}}\\
     & \leq x_{v,b_{j+1}}+P_u- x_{v,b_{j+1}} \tag{by \eqref{eq:X-lower-bound}, $\alpha \ge x_{v,b_{j+1}}$}\\
     &= P_u \label{eq:left-window-c8}
\end{align}

Fix the pair $(a_i,b_j)$ and an eligible destination $a_t$.
Let $\mathcal{B}$ be the event that \textsc{Shift-Left} shifts $u$
from $a_i$ to $a_t$ using this pair. If $\Pr[\mathcal{A}]=0$, then
$\Pr[\mathcal{B}]=0$. Hence assume $\Pr[\mathcal{A}]>0$.
The bound $\Pr[\mathcal{A}]\le P_u$ then gives $P_u>0$.

Let $\mathcal{D}_t$ be the event that $Y$ lies in the sampling
interval for $a_t$ in Algorithm~2. Then
$\Pr[\mathcal{D}_t]=(x_{u,a_t}-x_{u,a_{t+1}})/P_u$.
An actual shift using $(a_i,b_j)$ requires both $\mathcal{A}$
and $\mathcal{D}_t$. Since $\mathcal{A}$ depends only on $X$
and $\mathcal{D}_t$ only on $Y$, independence gives
\begin{align*}
\Pr[\mathcal{B}]
&\le \Pr[\mathcal{A}\cap\mathcal{D}_t]
 = \Pr[\mathcal{A}]\,\Pr[\mathcal{D}_t] \\
&\le P_u \cdot \frac{x_{u,a_t}-x_{u,a_{t+1}}}{P_u}
 = x_{u,a_t}-x_{u,a_{t+1}}.
\end{align*}

Fix a left vertex $u$ and a destination label $a_t$.
Let $f_0$ be the map
obtained after rounding and before any shifts. For a given $X$, let $a_i=f_0(u)$ and let $b_j$ be the largest
initial rounded label among the neighbors of $u$. If $u$ is
shifted to the left, its triggering pair is $(a_i,b_j)$.
This follows from Claim~\ref{b-j+1}.
Fix a pair $(i,j)$ that can trigger such a shift and let
$P_{u;i,j}=\sum_{\substack{s<i\\a_s b_j\in E(H)}}(x_{u,a_s}-x_{u,a_{s+1}})$.
By \eqref{eq:left-window-c5} and \eqref{eq:left-window-c8}, the probability that the
rounding produces this pair is at most $P_{u;i,j}$. If $a_t$
is an eligible destination, the independent threshold $Y$
selects it with probability $(x_{u,a_t}-x_{u,a_{t+1}})/P_{u;i,j}$.
Thus the probability that this pair causes $u$ to shift to
$a_t$ is at most $(x_{u,a_t}-x_{u,a_{t+1}})$.

As $X$ increases, both $i$ and $j$ are nonincreasing. Each
change of pair decreases $i+j$ by at least one, so at most
$p+q-1$ distinct pairs occur. The probability that $u$ rounds
directly to $a_t$ and stays there is at most $x_{u,a_t}-x_{u,a_{t+1}}$.
Consequently,
\[
 \Pr[f(u)=a_t]\le (1+p+q-1)(x_{u,a_t}-x_{u,a_{t+1}})
 = |V(H)|\,(x_{u,a_t}-x_{u,a_{t+1}}).
\]

For \textsc{Shift-Right}, fix a sampling pair $(I,j)$, where
$I=i_v$ is the largest initial label index among the neighbors
of $v$ and $b_j$ is the initial label of $v$. The original
rounding maps the corresponding edge to $H'$. In the right-shift case $b_j$ has no neighbor after $a_i$ and $I \ge i$, we have $a_Ib_j\in E'$.

Let $M_h=\max_{z\in N_G(v)}x_{z,a_h}$. For this pair to occur,
we must have
\[
  M_{I+1}<X\le M_I,\qquad x_{v,b_{j+1}}<X\le x_{v,b_j}.
\]
Let $z$ attain $M_I$ and let $P_v$ be the total LP mass of the
eligible images. If $a_I$ has a neighbor after $b_j$,
let $b_\ell$ be its first such neighbor. By (C6) and
monotonicity,
\[
  M_I\le x_{v,b_\ell}+P_v\le x_{v,b_{j+1}}+P_v.
\]
Otherwise, (C7) gives
\[
  M_I-M_{I+1}\le x_{z,a_I}-x_{z,a_{I+1}}\le P_v.
\]
In either case the common $X$-window has length at most $P_v$. An actual shift to an eligible $b_s$ using this pair requires both $X$ in this window and $Y$ in the sampling interval for $b_s$. By independence, its probability is at most $P_v\cdot(x_{v,b_s}-x_{v,b_{s+1}})/P_v=x_{v,b_s}-x_{v,b_{s+1}}$.

Both $I$ and $j$ are nonincreasing in $X$, so at most $p+q-1$
pairs occur. Including the contribution from direct rounding
gives \eqref{eq:right-marginal}.
\end{proof}

\begin{theorem}\label{de-random}
On a feasible side-preserving instance, Algorithm~\ref{alg:MinHom}
returns a homomorphism using only permitted pairs, with expected
cost at most $|V(H)|$ times the optimal cost. The algorithm can be
derandomized to obtain a deterministic $|V(H)|$-approximation algorithm.
\end{theorem}

\begin{proof}
The coefficients $\widehat c$ are nonnegative and agree with $c$ on
every output label. By Lemma~\ref{pr-bound} and linearity of expectation,
\begin{align*}
\mathbb{E}[W']&=\mathbb{E}\left[\sum\limits_{u,i} \widehat c(u,a_i)(\chi_{u,a_i}-\chi_{u,a_{i+1}})+ \sum\limits_{v,j} \widehat c(v,b_j)(\chi_{v,b_j} -\chi_{v,b_{j+1}})\right] \\
&=\sum\limits_{u,i} \widehat c(u,a_i)\mathbb{E}[\chi_{u,a_i}-\chi_{u,a_{i+1}}]+\sum\limits_{v,j} \widehat c(v,b_j)\mathbb{E}[\chi_{v,b_{j}}-\chi_{v,b_{j+1}}] \\
&\leq |V(H)|\left(\sum\limits_{u,i} \widehat c(u,a_i)(x_{u,a_i}-x_{u,a_{i+1}})+\sum\limits_{v,j} \widehat c(v,b_j)(x_{v,b_j}-x_{v,b_{j+1}})\right) \\
&\leq |V(H)|W\leq |V(H)|W^*.
\end{align*}
Thus Algorithm \ref{alg:MinHom} outputs a homomorphism
whose expected cost is at most $|V(H)|$ times the minimum cost. It can be transformed to a deterministic
algorithm as follows.
Sort the distinct LP values
$x_{u,a_i}$ and $x_{v,b_j}$ together with $0$ and $1$.
The initial rounding $f_0$ is constant on each interval $(L,U]$
between consecutive values, so we use $X=U$ as its representative.

For each fixed $X=U$, construct the stored list $F(G)$ and collect
the normalized cumulative cutoffs for both \textsc{Shift-Left} and
\textsc{Shift-Right} for every stored tuple, using the anchors
specified in Algorithm~\ref{alg:MinHom}. Omit lists of zero total
mass, since every executed shift has positive total mass.
Add $0$ and $1$ to these cutoffs and sort the distinct values.
With a fixed tie-breaking rule, the algorithm has the same output
throughout each resulting $Y$-interval $(L',U']$, so we test
$(X,Y)=(U,U')$.

There are polynomially many $X$-intervals. For each representative
$X=U$, there are at most two lists of cutoffs per stored tuple,
each of length at most $|V(H)|$. Each cutoff is a ratio of sums of
polynomially many LP values of polynomial bit length, so its bit length
is polynomial in the input size. Thus we test polynomially many
pairs and return the least-cost homomorphism found. Every output
of the randomized algorithm is represented among the tested pairs,
so the returned cost is at most the expected cost, which is at most
$|V(H)|W^*$.
\end{proof}

\section{A dichotomy for approximating \textsc{MinHOM} on graphs}
\label{sec-majority}

Feder et al.~\cite{feder2003bi} proved that $\textsc{LHOM}(H)$ is solvable in polynomial time iff $H$ is a \emph{bi-arc} graph iff $H$ admits a conservative majority polymorphism. We recall the definition. 

\begin{remark} We are aware of the error in \cite{ICALP-RafieyRS19}, which claims that bi-arc graphs (admitting a conservative majority) admit a contact-factor approximation. This was also pointed out by \cite{DeHaanHuangLee2025,KozikZivny2026}.  
\end{remark}

Let $C$ be a circle with two distinguished points $p$ and $q$. A \emph{bi-arc} is an ordered pair of arcs $(N,S)$ on $C$ such that $p\in N\not\ni q$ and $q\in S\not\ni p$. A graph $H$ is a \emph{bi-arc graph} if there exists a family $\{(N_x,S_x): x\in V(H)\}$ such that, for any (not necessarily distinct) $x,y\in V(H)$:
\begin{itemize}
    \item if $xy\in E(H)$, then neither $N_x$ intersects $S_y$ nor $N_y$ intersects $S_x$;
    \item if $xy\notin E(H)$, then both $N_x$ intersects $S_y$ and $N_y$ intersects $S_x$.
\end{itemize}
We call such a family a \emph{bi-arc representation} of $H$. Note that a bi-arc representation cannot contain $(N,S),(N',S')$ with $N\cap S'\neq\emptyset$ and $S\cap N'=\emptyset$ (and vice versa). Vertices with self-loops are allowed.

\begin{theorem}[\cite{brewster2008near,feder2003bi}]
A graph admits a conservative majority polymorphism if and only if it is a bi-arc graph.
\end{theorem}

We will use two known facts about reflexive graphs: (i) a reflexive graph admits a min-ordering iff it is an interval graph \cite{feder2012interval}; and (ii) if a reflexive graph $H$ is not an interval graph, then $\textsc{LHOM}(H)$ is NP-complete \cite{FederHell-list-reflexive}. The latter implies that $\textsc{MinHOM}(H)$ is inapproximable for any non-interval reflexive $H$. The approximation for reflexive interval targets was given in \cite{arash-esa}.

\begin{theorem}
\label{thm:reflexive-interval-approx}
Let $H$ be reflexive. Then $\textsc{MinHOM}(H)$ admits a $|V(H)|$-approximation if $H$ is an interval graph, and is not approximable otherwise.
\end{theorem}

\begin{corollary}
\label{cor:min-ordering}
If a graph $H$ admits a min-ordering, then $\textsc{MinHOM}(H)$ admits a $|V(H)|$-approximation algorithm.
\end{corollary}

\begin{proof}
The finite input costs are binary-encoded nonnegative rationals.
Let $L(u)$ be the permitted target labels at $u$, excluding any label
with cost $+\infty$. If $u$ has an input loop, intersect $L(u)$ with
the looped vertices of $H$ and delete the loop. This preserves the
feasible mappings and their costs. For each isolated vertex of the
resulting input graph, choose a cheapest label in $L(u)$, or report
infeasibility if $L(u)$ is empty.

Process each remaining input component separately. Its image must lie
in a single target component containing an edge, where a loop counts
as an edge. Each vertex of such a target component has a neighbor,
and the min-ordering restricts to that component. Try the procedure
below on every such target component and keep the cheapest feasible
output. If no candidate is feasible, report infeasibility. Since the
costs of input components add, an approximation factor at most the
size of the chosen target component suffices for the claimed bound on
the original instance.

For the remainder of the proof, write $G,H$ for the two components
and restrict each $L(u)$ to $V(H)$.
Let $a_1,\ldots,a_n$ be a min-ordering of $H$, where $n=|V(H)|$.
Use (C1)--(C8) of the LP in Section~3 with one tail vector per
vertex and $x_{u,n+1}=0$. Impose the edge constraints on both
orientations of each input edge, with the same order on both sides.
For every forbidden label, impose
\begin{equation*}
  x_{u,i}=x_{u,i+1}
  \qquad (u\in V(G),\ a_i\notin L(u)).
  \tag{C9}
\end{equation*}
The objective is
$\sum_{u\in V(G)}\sum_{i:\,a_i\in L(u)}
c(u,a_i)(x_{u,i}-x_{u,i+1})$.
Every homomorphism respecting the lists gives an integral feasible
solution of the same cost, so discard the candidate if the LP is
infeasible. Define $E'$ and $H'$
in this common order as in Definition~\ref{max-edge}. The argument of
Lemma~\ref{H'-homomorphism} applies to each edge after rounding with
the common threshold $X$, so the initial map is $f_0:G\to H'$.

The two shift procedures become one \textsc{Shift-Back} routine.
Process the stored original nonedges in decreasing order of $i+j$.
While a tuple with original labels $(a_i,a_j)$ still has a missing
current image, choose an unshifted endpoint whose original label has
no neighbor after the other original label. For example, for an
eligible $u$ at $a_i$, let $a_J$ be its largest initial neighbor label,
so $J\ge j$. Shift $u$ to a neighbor of $a_J$ before $a_i$ using the
same LP weights and shared threshold $Y$ as in Algorithm~\ref{alg:shift-left-right}.
The pair $a_ia_J$ is in $E'$ by the guard and $f_0:G\to H'$.
The positivity argument from Lemma~\ref{pr-bound} applies using an
initial neighbor at $a_J$. Each shift strictly decreases the label,
and each vertex shifts at most once.

By (C9), a forbidden label has an empty initial rounding interval
$(x_{u,i+1},x_{u,i}]$. Its weight in a shift sampler is zero, so its
two cumulative cutoffs coincide and its sampling interval is empty
as well. This holds for all thresholds used by the algorithm.
Therefore the output respects $L(u)$ at each vertex and satisfies
the deleted input loops.

For an edge with original labels $(a_i,a_j)$, if both endpoints have
shifted then their witness edges are $a_ta_J$ and $a_Ia_\ell$ with
$t<i\le I$ and $\ell<j\le J$. The min rule gives $a_ta_\ell\in E(H)$.
If only the first endpoint has shifted and $a_ta_j$ is missing, the
min rule with $a_ta_J$ rules out any edge $a_ha_j$ with $h\ge i$.
Thus the original $a_ia_j$ was missing and the second endpoint can
shift by its guard. The opposite case is symmetric. If neither
endpoint has shifted, Observation~\ref{observation-2} gives a guard
for an original nonedge. Hence each stored tuple is repaired in at
most two shifts, and any later change at its endpoints leaves both
shifted and therefore adjacent. An originally genuine edge remains
genuine by the same min-rule argument.

For the cost bound, fix $u$, a destination $a_t$ of positive LP mass,
and a sampling anchor $a_j$ adjacent to $a_t$. Write
$\Delta_{u,h}=x_{u,h}-x_{u,h+1}$ and let
$A_j=(\alpha,\beta]$ be the $X$-interval on which $a_j$ is the maximum
initial neighbor label, with $\alpha=\max_{z\in N_G(u)}x_{z,j+1}$
and $\beta=\max_{z\in N_G(u)}x_{z,j}$. Put
\[
B_i=(x_{u,i+1},x_{u,i}],\qquad
P_i=\sum_{\substack{h<i\\a_ha_j\in E(H)}}\Delta_{u,h}.
\]
Let the possible origins be the indices $i>t$ with $a_ia_j\in E'$
and $B_i\cap A_j\ne\varnothing$. If there are no such origins, the
anchor contributes zero. Otherwise write $i_-,i_+$ for the smallest
and largest such indices.
The full intervals $B_h$ for neighbors $a_h$ of $a_j$ with
$i_-<h<i_+$ lie in $A_j$ and are disjoint from the origin windows.
Their total length is $P_{i_+}-P_{i_-}$ because $a_{i_-}a_j$ is
missing. Both these full intervals and the origin windows lie in
$(x_{u,s},\beta]$ if $a_s$ is the first neighbor of $a_j$ after
$a_{i_+}$, and in $A_j$ if there is no such neighbor.
Applying (C5) or (C8), respectively, at $(i_+,j)$ to a neighbor
attaining $\beta$ bounds the length of that containing interval
by $P_{i_+}$. Subtracting $P_{i_+}-P_{i_-}$ shows that the
origin windows have total length at most $P_{i_-}$.

For each origin $i$, the independent threshold $Y$ selects $a_t$
with probability $\Delta_{u,t}/P_i$, with $P_i\ge P_{i_-}\ge\Delta_{u,t}>0$.
Thus the shift contribution for the fixed anchor is at most
$\Delta_{u,t}$. Since an added pair has $j\ge2$, there are at most
$n-1$ shift anchors. Direct rounding adds at most $\Delta_{u,t}$,
giving $\Pr[f(u)=a_t]\le n\Delta_{u,t}$ and expected cost at most
$n$ times the LP optimum. The same breakpoint enumeration as in
Theorem~\ref{de-random} derandomizes the algorithm, using the
\textsc{Shift-Back} cutoffs for each fixed $X$.
\end{proof}

\begin{figure}[ht]
\centering
\includegraphics[scale=0.40]{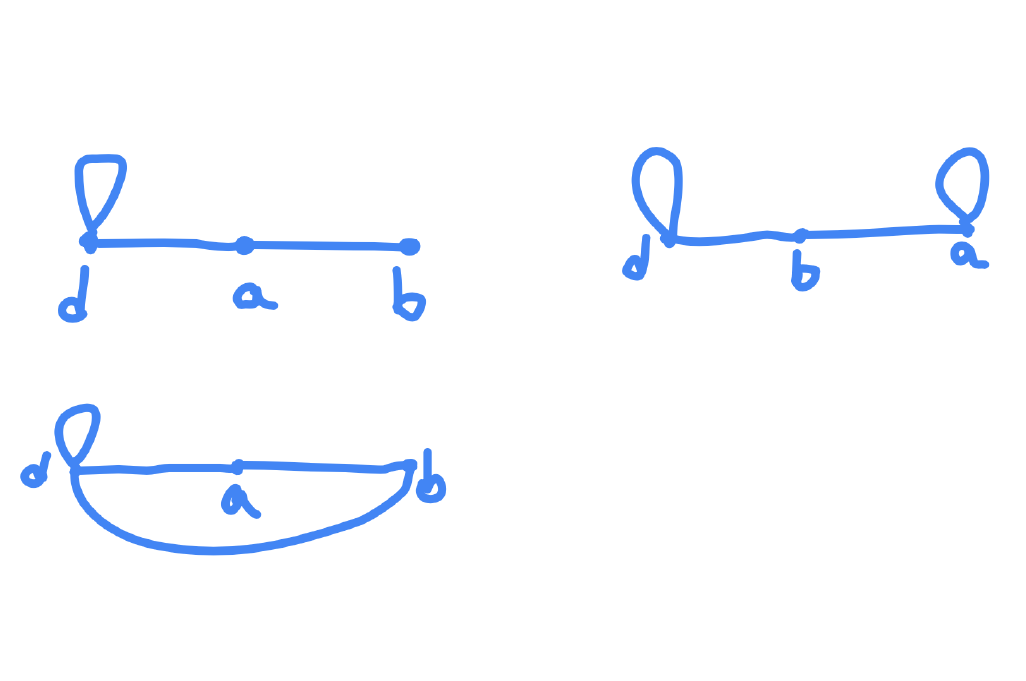}
\caption{\small Induced obstructions to a min-ordering used in this section.}
\label{fig:min-ordering-mix}
\end{figure}

\paragraph{Forbidden obstructions for min-ordering within bi-arc graphs.}
We next characterize when a bi-arc graph admits a min-ordering by forbidding a small set of induced subgraphs (Figure~\ref{fig:min-ordering-mix}).

We regard the edge relation as
symmetric. Thus a linear order $\preceq$ is a min-ordering if
\[
xy,x'y'\in E(H)
\quad\Longrightarrow\quad
\min\nolimits_{\preceq}\{x,x'\}\,
\min\nolimits_{\preceq}\{y,y'\}\in E(H).
\]
For a self-contained description of Figure~\ref{fig:min-ordering-mix}, let $F_1,F_2,F_3$ have
vertex set $\{a,b,d\}$ and edge sets
\[
E(F_1)=\{ab,ad,dd\}, \quad E(F_2)=\{ab,ad,bd,dd\}, \quad E(F_3)=\{aa,ab,bd,dd\}.
\]
The graph $F_3$ has two looped vertices and is used in
Lemma~\ref{loop-vertex-loop} as an example outside the bi-arc class.

\begin{theorem}\label{thm:biarc-min-order}
Let $H$ be a connected bi-arc graph containing at least one loop.
Then $H$ admits a min-ordering if and only if it contains none of
$F_1,F_2$ as an induced subgraph.
\end{theorem}

\begin{proof}
Suppose first that $H$ admits a min-ordering. The restriction of this
ordering to any induced subgraph is again a min-ordering. For every edge
$xy$, applying the min-rule to $xy$ and $yx$ shows that the earlier of
$x$ and $y$ must have a loop. Consequently, two loopless vertices cannot
be adjacent, and every loopless vertex must follow all its neighbours.
The first observation rules out $F_1$ and $F_2$.

Conversely, suppose that $H$ contains none of $F_1,F_2$ as an
induced subgraph, and let
$I=\{x\in V(H):xx\notin E(H)\}$
be the set of loopless vertices. We first show that $I$ is independent.
If not, let $C$ be a connected component of $H[I]$ containing an edge.
Since $H$ is connected and has a looped vertex, there is an edge $rx$
with $x\in V(C)$ and $r\notin V(C)$. The vertex $r$ must be looped:
otherwise it would belong to the same component of $H[I]$ as $x$.
As $C$ is connected and has at least two vertices, $x$ has a neighbour
$y$ in $C$. The subgraph induced by $\{r,x,y\}$ is isomorphic to $F_1$
if $ry\notin E(H)$, and to $F_2$ if $ry\in E(H)$. This is a contradiction.
Hence $I$ is independent.

By the theorem of Larose and Lema\^{i}tre~\cite{LaroseLemaitre2013},
a bi-arc graph with no edge between two loopless vertices admits
conservative totally symmetric idempotent polymorphisms of all arities.
Regarding $H$ as a symmetric digraph, the theorem of Hell, Rafiey,
and Rafiey~\cite{HellRafieyRafiey2024} implies that $H$ admits a
conservative semilattice polymorphism $s$. Here we use their equivalence
between conservative set polymorphisms and conservative semilattice
polymorphisms, together with the equivalence between conservative set
polymorphisms and conservative totally symmetric polymorphisms of all
arities.

For completeness, define a relation $\preceq$ on $V(H)$ by
$x\preceq y \quad\Longleftrightarrow\quad s(x,y)=x.$
Idempotence gives reflexivity. Commutativity gives antisymmetry, and
conservativity together with commutativity gives totality. If
$x\preceq y$ and $y\preceq z$, associativity gives
$s(x,z) = s(s(x,y),z) = s(x,s(y,z)) = s(x,y) = x,$
so $\preceq$ is transitive. Therefore $\preceq$ is a linear order and
$s(x,y)=\min_{\preceq}\{x,y\}$. Since $s$ is a polymorphism,
$xy,x'y'\in E(H) \quad\Longrightarrow\quad s(x,x')s(y,y')\in E(H).$
Thus $\preceq$ is a min-ordering of $H$.
\end{proof}

\begin{remark}[General formulation]
For an arbitrary bi-arc graph $H$, with no connectedness or loop
assumption, the argument proves the more general characterization
\[
H\text{ admits a min-ordering}
\quad\Longleftrightarrow\quad
\{x\in V(H):xx\notin E(H)\}\text{ is independent}.
\]
Indeed, necessity follows by applying the min-rule to the two
orientations of an edge between loopless vertices, and sufficiency
follows from the same two polymorphism theorems.
The characterization by $F_1,F_2$ requires an additional hypothesis:
the loopless graph $K_2$ is bi-arc and contains none of $F_1,F_2$,
but has no min-ordering. More generally, the exclusion of $F_1,F_2$
characterizes min-orderability in the bi-arc class if every connected
component containing an edge has a loop.
\end{remark}

\subsection{UGC-hard instances of \textsc{MinHOM}$(H)$ and Dichotomy}

In this subsection we show hardness of approximation for the obstructions
$F_1$ and $F_2$ and prove the dichotomy.

\begin{lemma}\label{OCT-obstruction}
Let $H$ have vertex set $\{a,b,d\}$ and edge set
$\{ab,ad,bd,dd\}$. Assuming UGC, it is NP-hard to approximate
$\operatorname{MinHOM}(H)$ within any constant factor.
\end{lemma}

\begin{proof}
We give a cost-preserving reduction from \textsc{Odd Cycle
Transversal}. Given a graph $G$, retain $G$ as the input graph
and set $c(u,d)=1$ and $c(u,a)=c(u,b)=0$ for every
$u\in V(G)$.

Let $S$ be an odd-cycle transversal of $G$, and let $(A,B)$
be a bipartition of $G-S$. Map the vertices of $S$ to $d$,
those of $A$ to $a$, and those of $B$ to $b$. Since $d$ has
a loop and is adjacent to both $a$ and $b$, this defines a
homomorphism from $G$ to $H$ of total cost $|S|$.

Conversely, let $f:G\to H$ be a homomorphism, and set
$S=f^{-1}(d)$. The restriction of $f$ to $G-S$ is a
homomorphism to the loopless edge $ab$. Hence $G-S$ is
bipartite, so $S$ is an odd-cycle transversal. Moreover,
$|S|$ equals the total cost of $f$.

Thus the reduction preserves both solution costs and
approximation factors. The result follows from the
UGC-based inapproximability of \textsc{Odd Cycle Transversal}
\cite{GhoshalLouis-SODA-2021}.
DeHaan, Huang, and Lee also proved the UGC-hardness of this target
via weighted \textsc{Minimum Uncut} \cite{DeHaanHuangLee2025}.
\end{proof}
%

\begin{lemma}\label{loop-edge}
Let $H$ have vertex set $\{a,b,d\}$ and edge set
$\{ab,ad,dd\}$. Assuming UGC, it is NP-hard to approximate
$\operatorname{MinHOM}(H)$ within any constant factor.
\end{lemma}

\begin{proof}
We reduce from weighted \textsc{Minimum Uncut}. Let $G$ be an input
graph with nonnegative rational edge weights $w(e)$, and let
$W=\sum_{e\in E(G)}w(e)$. Construct $G'$ by introducing a
vertex $u'$ for every $u\in V(G)$ and replacing every edge
$e=uv$ by a path
$P_e=(u',e_1,e_2,e_3,e_4,v')$ of length five. The internal
vertices of distinct paths are disjoint.

For every original vertex $u$, set
$c(u',a)=c(u',b)=0$ and $c(u',d)=W$.
For every internal vertex $e_i$, set
$c(e_i,a)=c(e_i,b)=0$ and $c(e_i,d)=w(e)$.
Write $C(f)$ for the total cost of a homomorphism $f$.

Consider a partition $(V_a,V_b)$ of $V(G)$ whose uncut edges
have total weight $K$. Map $u'$ to $a$ when $u\in V_a$ and to $b$ when
$u\in V_b$. Extend this assignment along each path $P_e$
according to the following table:
\[
\begin{array}{c|c|c}
(f(u'),f(v')) & \text{Images along }P_e
             & \text{Internal cost}\\ \hline
(a,b) & (a,b,a,b,a,b) & 0\\
(b,a) & (b,a,b,a,b,a) & 0\\
(a,a) & (a,d,d,a,b,a) & 2w(e)\\
(b,b) & (b,a,d,d,a,b) & 2w(e)
\end{array}
\]
Each row describes a walk in $H$. Therefore the resulting
mapping is a homomorphism of total cost $2K$. In particular,
the optimum cost of the constructed instance is at most
twice the minimum uncut weight in $G$.

Conversely, let $f:G'\to H$ be any homomorphism.
If $C(f)\ge W$, any partition of $V(G)$ has uncut weight
at most $W\le C(f)$.

Suppose instead that $C(f)<W$. Then no original vertex
$u'$ is mapped to $d$. Define
$V_a=\{u:f(u')=a\}$ and $V_b=\{u:f(u')=b\}$.
If $uv$ is uncut, the images of the endpoints of $P_{uv}$
are equal. Since deleting the loop $dd$ from $H$ leaves
a bipartite graph, an odd-length walk with equal endpoints
must traverse $dd$. Both endpoints of that traversal are
internal vertices of $P_{uv}$, so this path contributes
at least $2w(uv)$ to $C(f)$. The internal vertices of the paths
are disjoint, so the total uncut weight is at most $C(f)/2$.

Thus, in either case, we can obtain in polynomial time
a partition with uncut weight at most $C(f)$. A
$\rho$-approximation for $\operatorname{MinHOM}(H)$ would
therefore yield a $2\rho$-approximation for
weighted \textsc{Minimum Uncut}. The lemma follows from the
UGC-based hardness of weighted \textsc{Minimum Uncut}, which is
the complement of the \textsc{Max Cut} promise gap in
\cite[Corollary~2]{khot2007optimal}.
\end{proof}

\begin{lemma}\label{loop-vertex-loop}
Let $H$ have vertex set $\{a,b,d\}$ and edge set
$\{aa,ab,bd,dd\}$. Then $H$ admits no conservative majority
polymorphism, and $\operatorname{LHOM}(H)$ is NP-complete.
Consequently, unless $P=NP$, $\operatorname{MinHOM}(H)$
admits no polynomial-time approximation algorithm with
any finite multiplicative guarantee, even when all costs
belong to $\{0,1\}$.
\end{lemma}

\begin{proof}
Suppose that $g:H^3\to H$ is a conservative majority
polymorphism, and put $x=g(a,b,d)$.
The majority identities give
$g(a,a,d)=a$, $g(a,d,d)=d$, and $g(b,a,b)=b$.

The tuple $(a,b,d)$ is adjacent in $H^3$ to both
$(a,a,d)$ and $(a,d,d)$. Since $g$ preserves adjacency,
$x$ must be adjacent to both $a$ and $d$.
The only such vertex is $b$, so $g(a,b,d)=b$.

However, $(a,b,d)$ is also adjacent to $(b,a,b)$.
Applying $g$ would therefore imply that $bb\in E(H)$,
a contradiction.

The conservative-majority characterization gives that $H$ is
non-bi-arc. By the list homomorphism dichotomy for undirected graphs,
$\operatorname{LHOM}(H)$ is NP-complete
\cite{feder2003bi}.

To obtain the approximation consequence, take an instance
$(G,L)$ of $\operatorname{LHOM}(H)$ and define
$c(u,h)=0$ if $h\in L(u)$ and $c(u,h)=1$ otherwise.
The resulting $\operatorname{MinHOM}(H)$ instance always
has a homomorphism, since every vertex can be mapped to
the looped vertex $a$. Its optimum cost is zero if and
only if $(G,L)$ admits a list homomorphism.

Any approximation algorithm with a finite multiplicative
guarantee must return a zero-cost solution whenever the
optimum is zero. Such an algorithm would therefore decide
$\operatorname{LHOM}(H)$ in polynomial time, contradicting
$P\ne NP$.
\end{proof}

\begin{theorem}
\label{thm:dichotomy}
Let $H$ be a connected graph.
\begin{enumerate}
  \item If $H$ is irreflexive, then, assuming $\mathrm{P}\ne\mathrm{NP}$,
  $\textsc{MinHOM}(H)$ admits a polynomial-time constant-factor
  approximation if and only if $H$ is bipartite and admits a
  bipartite min-ordering.

  \item If $H$ has at least one looped vertex, then, assuming the
  Unique Games Conjecture and $\mathrm{P}\ne\mathrm{NP}$,
  $\textsc{MinHOM}(H)$ admits a polynomial-time constant-factor
  approximation if and only if $H$ admits a min-ordering of its
  symmetric edge relation.
\end{enumerate}
\end{theorem}

\begin{proof}
Suppose first that $H$ is irreflexive. If $H$ is bipartite, apply
Theorems~\ref{cas} and \ref{tm:min-ordering-bipartite}.
If $H$ is nonbipartite, ordinary $H$-coloring is NP-complete
\cite{hell1990complexity}. Setting all costs to zero, an approximation
algorithm for $\textsc{MinHOM}(H)$ would decide $H$-colorability by
returning a verifiable homomorphism on every feasible input.

Now suppose that $H$ has a loop. If $H$ admits a min-ordering, then
Corollary~\ref{cor:min-ordering} gives a $|V(H)|$-approximation.
For the converse, suppose $\textsc{MinHOM}(H)$ admits a constant-factor
approximation. If $H$ were non-bi-arc, then $\textsc{LHOM}(H)$ would be
NP-complete by the dichotomy of Feder et al.~\cite{feder2003bi}.
Given a list instance, charge $0$ for labels in each vertex's list
and $1$ for labels outside it. The loop guarantees a feasible
homomorphism, and a zero-cost homomorphism exists exactly when the
list instance is feasible. A finite-factor approximation would decide
the list problem, contrary to $\mathrm{P}\ne\mathrm{NP}$.

Thus $H$ is bi-arc. If $H$ contained $F_1$ or $F_2$ as an induced
subgraph, Lemma~\ref{loop-edge} or Lemma~\ref{OCT-obstruction},
respectively, together with Lemma~\ref{subgraph-no-ptas}, would
rule out a constant-factor approximation under UGC. Hence $H$
contains neither $F_1$ nor $F_2$ as an induced subgraph.
Theorem~\ref{thm:biarc-min-order} now gives a min-ordering of $H$.
\end{proof}

\section{Inapproximability of H-coloring for graphs}\label{sec:hardness}

We say an optimization problem $\mathcal{P}$ is {\em $\alpha$-approx-hard}, $\alpha>0$, if it is NP-hard to find an $\alpha$-approximation for $\mathcal{P}$. Note that if $\mathcal{P}$ is a maximization problem then $\alpha \le 1$, and if it is a minimization problem then $\alpha \ge 1$.

We also use another notion of inapproximability under the \textsc{Unique Game Conjecture} \cite{Khot02UGC}, UGC for short. We say an optimization problem $\mathcal{P}$ is \emph{$\alpha$-UG-hard} if it is UG-hard to approximate $\mathcal{P}$ within factor $\alpha$. See \cite{austin-MIS} for further details.

A nice property of the MinHOM problem is that the hardness results for approximation are ``carried over'' by induced sub-graphs. This means if MinHOM($H$) is $\alpha$-approx-hard or it is $\alpha$-UG-hard, then the same holds for any graph which has $H$ as its induced sub-graph. Informally speaking, such a property holds since the cost functions in the MinHOM problem are part of inputs, hence, modifying cost functions gives rise to hardness results for every graph $H'$ which has $H$ as its induced graph. This is proved formally as follows.

\begin{lemma}[Hardness of approximation for sub-graph]
\label{subgraph-no-ptas}
Let $H$ be an induced sub-graph of graph $H'$. If MinHOM($H$) is $\alpha$-approx-hard [$\alpha$-UG-hard], then MinHOM($H'$) is $\alpha$-approx-hard [$\alpha$-UG-hard].
\end{lemma}

\begin{proof}
Let $G,H$ together with cost function $c : G \times H \rightarrow \mathbb{Q}_{\ge 0}$ be an instance of MinHOM($H$). Let $B=|V(G)|\max_{u\in V(G),\,h\in V(H)}c(u,h)$.
Construct an instance of MinHOM($H'$) with graphs $G,H'$ and cost function $c' : G \times H' \rightarrow \mathbb{Q}_{\ge 0}$ where $c'(u,i)=c(u,i)$ for every $u \in G$ and $i \in H$, otherwise, for every $u \in G$ and $i \in H' \setminus H$, $c'(u,i)=W$ where $W > \alpha B$.

Every homomorphism to $H$ is a homomorphism to $H'$ of the
same cost. Conversely, any homomorphism to $H'$ of cost less
than $W$ uses only vertices in $V(H)$ and is therefore a
homomorphism to $H$, since $H$ is induced.

If the original instance is feasible, then
$\mathrm{OPT}_{H'}=\mathrm{OPT}_{H}\le B$. An
$\alpha$-approximate solution for $H'$ has cost at most
$\alpha B<W$, so it gives an $\alpha$-approximate solution
for $H$. If the original instance is infeasible, every
homomorphism to $H'$, if one exists, costs at least $W$.

For a hardness gap with threshold $T$, choose
$W>\alpha\max\{B,T\}$. Then the reduction preserves the
gap between optimum at most $T$ and optimum greater than
$\alpha T$, including infeasible instances in the latter case.
\end{proof}

\subsection{Hardness of approximation for graphs}
\label{sec:hard_proof_graph}

In this subsection we prove that if MinHOM($H$) is NP-complete, then MinHOM($H$) does not admit any PTAS and in a sense a constant factor approximation is the best one can achieve. We start with the following theorems about the complexity of MinHOM($H$) for graph $H$.

\begin{figure}[tb]
\centering
\includegraphics[scale=0.65]{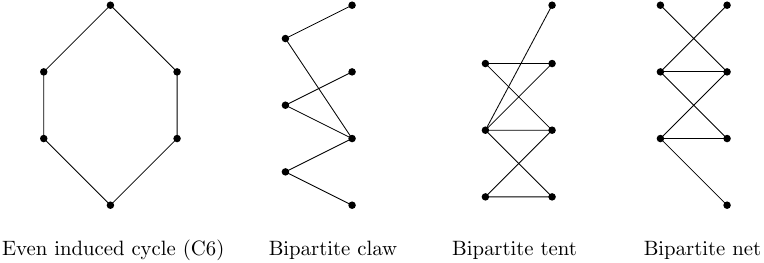}
\caption{\small Obstruction to min-max ordering in bipartite graphs, and making MinHOM($H$) NP-complete.}
\label{fig:claw-net-tent}
\end{figure}

\begin{theorem}[\cite{mincostungraph}]\label{mincost-theorem}
Let $H$ be a bipartite graph. Then MinHOM($H$) is polynomial-time solvable if and only if $H$ admits a min-max ordering (i.e., does not contain an induced cycle of length at least six, or a bipartite claw, or a bipartite net, or a bipartite tent, see Figure~\ref{fig:claw-net-tent}).
\end{theorem}

\begin{figure}[tb]
\centering
\includegraphics[scale=0.65]{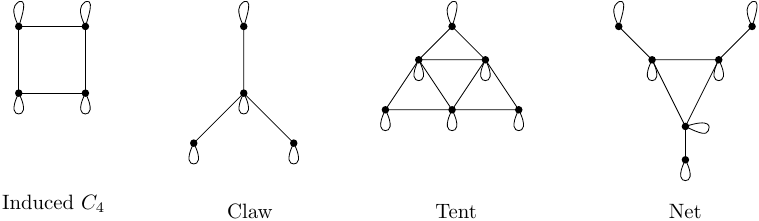}
\caption{\small Obstruction to min-max ordering in reflexive graphs, and making MinHOM($H$) NP-complete.}
\label{fig:reflexive-claw-net-tent}
\end{figure}

\begin{theorem}[\cite{mincostungraph}]\label{mincost-theorem-reflexive}
Let $H$ be a connected graph with at least one self-loop vertex. Then MinHOM($H$) is polynomial-time solvable if and only if $H$ is reflexive (every vertex has a self-loop) and admits a min-max ordering (i.e., does not contain an induced cycle of length at least four, or a claw, or a net, or a tent, see Figure~\ref{fig:reflexive-claw-net-tent}).
\end{theorem}

The obstruction to min-max ordering for graphs are invertible pairs \cite{hell2012dichotomy}. We say two distinct vertices $a$ and $b$ of graph (bigraph $a,b$ in the same partite set) $H$ is an {\em symmetrically invertible pair} if there exist two walks $P$ from $a$ to $b$ and $Q$ from $b$ to $a$ of the same length such that when $a_ia_{i+1}$, $b_ib_{i+1}$ are the $i$-th edge of $P$ and $Q$ then at least one of the $a_ib_{i+1},b_ia_{i+1}$ is not an edge of $H$. We use the existence of these obstruction in our gap preserving approximation reduction.

Before going to the main result, recall the following lemma that establishes the relationship between non-polynomial cases of the LHOM and the approximation of MinHOM.

\begin{lemma}[\cite{arash-esa}]\label{list-no-ptas}
If LHOM($H$) is not polynomial-time solvable then MinHOM($H$) does not have any approximation.
\end{lemma}

Now, we are ready to obtain hardness of approximation for MinHOM($H$) when $H$ is a graph.

\begin{theorem}\label{tm:MinHOM-1.38-hard-combine}
Let $H$ have a connected component that is neither a reflexive proper
interval graph nor an irreflexive proper interval bigraph. Then it is
\textbf{NP}-hard to approximate \textsc{MinHOM}$(H)$ within a factor
of $1.108$, and \textsc{MinHOM}$(H)$ is $1.199$-UG-hard.
\end{theorem}

\begin{proof}
By the exact dichotomy of Gutin et al.~\cite{mincostungraph}, the
hypothesis describes its \textbf{NP}-hard side. Fix a component $K$
of $H$ as in the hypothesis. We establish the two bounds for $K$ and
then apply Lemma~\ref{subgraph-no-ptas} to the induced subgraph $K$ of $H$.

If $K$ has both a looped and a loopless vertex, connectedness gives an
edge $ab$ with $aa\in E(K)$ and $bb\notin E(K)$. For the target
$K[\{a,b\}]$, give label $a$ cost one and label $b$ cost zero at each
input vertex. The vertices mapped to $a$ form a vertex cover, and
every vertex cover gives such a homomorphism at the same cost.
The Vertex Cover gaps below, together with
Lemma~\ref{subgraph-no-ptas}, give both bounds for $K$ in this case.

If $K$ is irreflexive and nonbipartite, $K$-coloring is
\textbf{NP}-complete~\cite{hell1990complexity}. Giving all labels zero
cost distinguishes optimum zero from infeasibility. If $K$ is
irreflexive and bipartite and has an induced cycle of length at least
six, or if $K$ is reflexive and has an induced cycle of length at least
four in its underlying simple graph, then $\textsc{LHOM}(K)$ is
\textbf{NP}-complete~\cite{list-circular-1999,fh}. Give each label in
the list of an input vertex cost zero and each other label cost one.
The resulting \textsc{MinHOM} instance has optimum zero on YES instances
and optimum at least one on NO instances, with optimum $+\infty$ when
infeasible. These reductions give hardness for any finite factor and,
by composition with the NP decision problem for the YES side of
Gap Unique Games, the required UG-hardness. By
Theorems~\ref{mincost-theorem} and~\ref{mincost-theorem-reflexive}, it
therefore suffices to treat the bipartite and reflexive claws, tents,
and nets. Each occurs as an induced subgraph in its respective case,
so its hardness transfers to $K$ by Lemma~\ref{subgraph-no-ptas}.

\begin{figure}[tb]
  \centering
  \includegraphics[width=.90\linewidth]{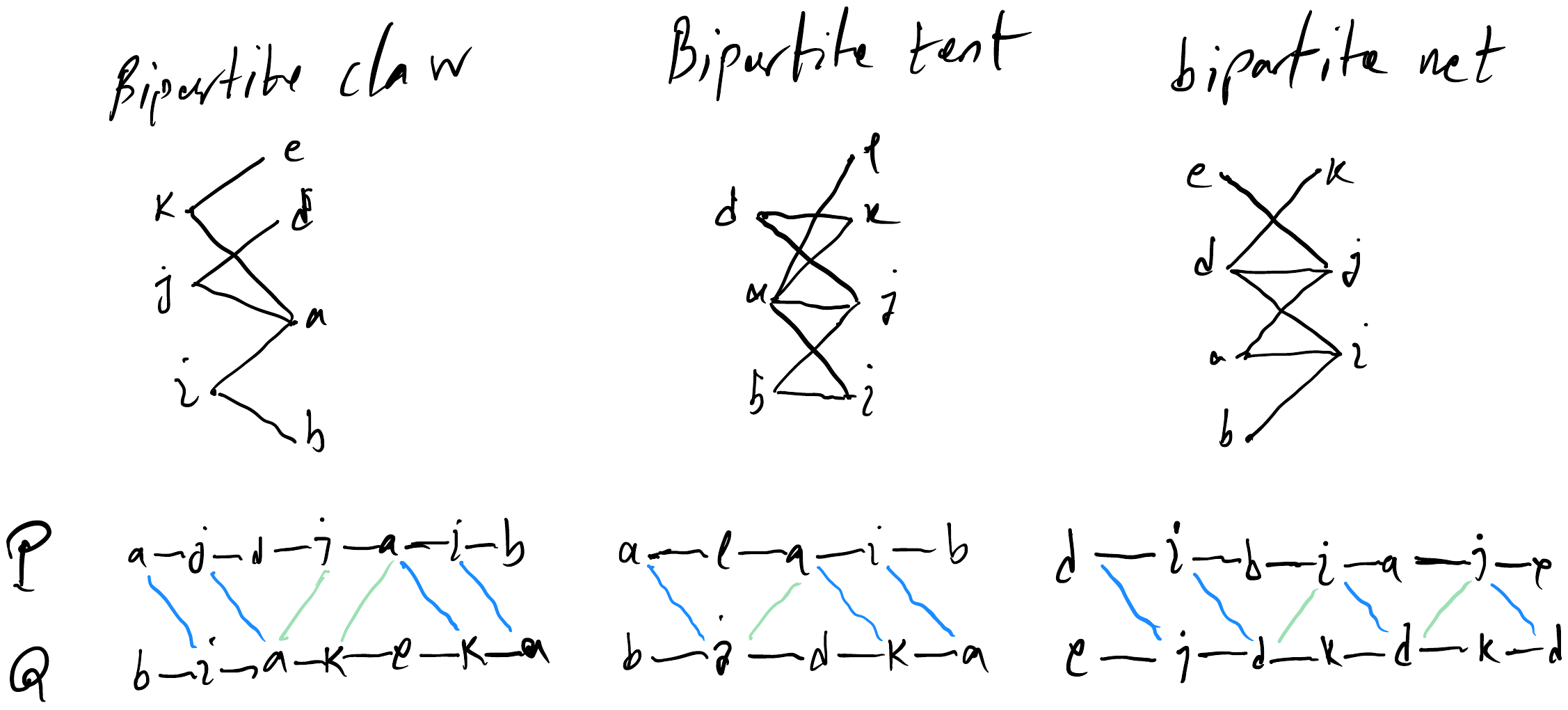}
  \caption{Invertible pairs for the bipartite claw, tent, and net. The net
  walks are $(d,i,b,i,a,j,e)$ and $(e,j,d,k,d,k,d)$.}
  \label{fig:claw-invert}
\end{figure}

\begin{figure}[tb]
  \centering
  \includegraphics[width=.88\linewidth]{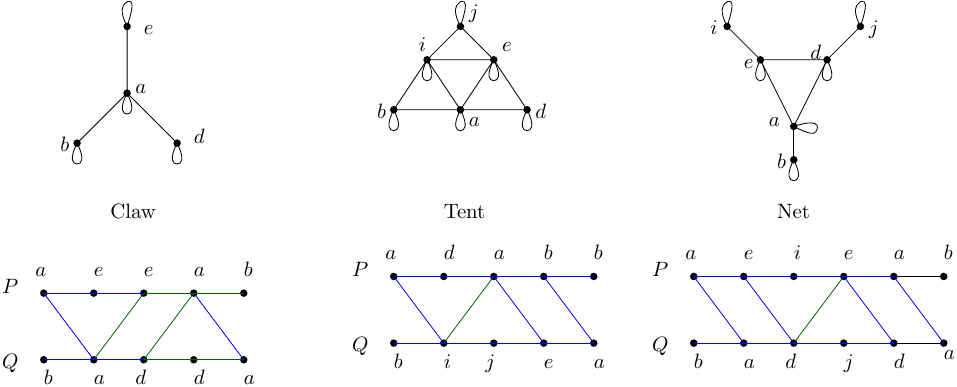}
  \caption{Invertible pairs for the reflexive claw, tent, and net.}
  \label{fig:reflexive-claw-invert}
\end{figure}

\paragraph{A common reduction for five targets.}
Let $G$ be a Vertex Cover instance on $\{x_1,\ldots,x_n\}$ and let
$\tau(G)$ denote its minimum vertex cover size. For each $x_r$
introduce three vertices $u_r,v_r,w_r$ in $G'$. For every edge
$x_rx_s\in E(G)$, connect $u_r$ to $v_s$ and $u_s$ to $v_r$ using the
connection specified in column $UV$ below. For each $r$, connect
$u_r$ to $w_r$ and $v_r$ to $w_r$ using columns $UW$ and $VW$.
A connection is either an edge or a two-edge path with a fresh
internal vertex. The target labels are those in
Figures~\ref{fig:claw-invert} and~\ref{fig:reflexive-claw-invert}.
Each ordered label pair gives the cost-zero and
cost-one label, respectively. An internal vertex has cost zero on
the labels in its listed set. Every unlisted label has cost $3n+1$.

\begin{center}
\begin{tabular}{@{}lcccccc@{}}
\toprule
Target & $u_r$ & $v_r$ & $w_r$ & $UV$ & $UW$ & $VW$ \\
\midrule
Bipartite claw & $(b,a)$ & $(d,a)$ & $(e,a)$
  & $\{i,j,k\}$ & $\{i,j,k\}$ & $\{i,j,k\}$ \\
Bipartite tent & $(b,a)$ & $(\ell,j)$ & $(d,a)$
  & edge & $\{i,k\}$ & edge \\
Reflexive claw & $(b,a)$ & $(d,a)$ & $(e,a)$
  & edge & edge & edge \\
Reflexive tent & $(b,e)$ & $(d,i)$ & $(j,a)$
  & edge & edge & edge \\
Reflexive net & $(b,a)$ & $(i,d)$ & $(j,e)$
  & $\{a,e\}$ & $\{a,d\}$ & edge \\
\bottomrule
\end{tabular}
\end{center}

In each row and for each connection, exactly one of the four
combinations of listed endpoint labels is forbidden, namely the pair
of cost-zero labels. In the bipartite claw, the cost-zero labels
$b,d,e$ have the distinct unique neighbors $i,j,k$, respectively,
and $a$ is adjacent to all three. In the bipartite tent, the $UV$ edge
allows $(b,j),(a,\ell),(a,j)$ and the $VW$ edge allows
$(\ell,a),(j,d),(j,a)$. On the $UW$ path, the allowed pairs
$(b,a),(a,d),(a,a)$ can use $i,k,i$, respectively, as their middle
labels. The pair $(b,d)$ has no common neighbor in $\{i,k\}$.
In the reflexive claw, each pair of distinct leaves is nonadjacent,
and the looped center is adjacent to all leaves. In the reflexive
tent, the forbidden pairs are $(b,d),(b,j),(d,j)$ in the three
columns, and each of the other listed pairs is adjacent in
Figure~\ref{fig:reflexive-claw-invert}. In the reflexive net, the
$UV$ path allows $(b,d),(a,i),(a,d)$ via $a,e,a$, respectively,
and the $UW$ path allows $(b,e),(a,j),(a,e)$ via $a,d,a$,
respectively. The pairs $(b,i)$ and $(b,j)$ have no common neighbor
in the corresponding middle lists. The $VW$ edge allows
$(i,e),(d,j),(d,e)$ and forbids $(i,j)$.

Given a vertex cover $C$ of $G$, assign the cost-one labels to $u_r$
and $v_r$ and the cost-zero label to $w_r$ if $x_r\in C$. If
$x_r\notin C$, assign the cost-zero labels to $u_r$ and $v_r$ and the
cost-one label to $w_r$. Every connection then has a cost-one endpoint
and can be realized. The resulting cost is $n+|C|$, so an optimal
homomorphism uses only listed labels, since $C=V(G)$ gives cost $2n$.
Conversely, for any homomorphism using only listed labels, let $C$
consist of the $x_r$ for which $u_r$ or $v_r$ uses a cost-one label.
Each source edge has an endpoint in $C$ because its $UV$ connection
forbids two cost-zero labels. If $x_r\notin C$, the local connections
force $w_r$ to use its cost-one label. If $x_r\in C$, either both
$u_r,v_r$ use cost-one labels or the one using its cost-zero label
forces $w_r$ to use a cost-one label. The local cost is therefore at
least $1$ off $C$ and at least $2$ on $C$. This proves
$\operatorname{OPT}(G')=n+\tau(G)$ for all five targets.

\paragraph{Reduction for the bipartite net.}
The construction uses the fact that $d$ is the unique neighbor of $k$,
as in Lemma~3.4 of Gutin et al.~\cite{mincostungraph}. For each $x_r$,
introduce a path $u_r-s_r-t_r-s'_r-v_r$. For each edge $x_rx_s$ of
$G$, add paths $u_r-\alpha_{r,s}-v_s$ and
$u_s-\alpha_{s,r}-v_r$ with fresh internal vertices. Give all unlisted
labels cost $4n+1$ and set the other costs as follows.
\begin{center}
\begin{tabular}{@{}lcc@{}}
\toprule
Vertex & Labels of cost $0$ & Labels of cost $1$ \\
\midrule
$u_r$ & $b$ & $d$ \\
$v_r$ & $e$ & $d$ \\
$s_r,s'_r$ & $k$ & $i,j$ \\
$t_r$ & $a$ & $d$ \\
$\alpha_{r,s}$ & $i,j$ & \textemdash \\
\bottomrule
\end{tabular}
\end{center}
For each $r$, the minimum cost of the vertex path, conditional on its
two endpoint labels, is given below.
\begin{center}
\begin{tabular}{@{}lccc@{}}
\toprule
Labels on $(u_r,v_r)$ & Labels on $(s_r,t_r,s'_r)$
 & Internal cost & Total cost \\
\midrule
$(b,e)$ & $(i,a,j)$ & $2$ & $2$ \\
$(b,d)$ & $(i,a,j)$ & $2$ & $3$ \\
$(d,e)$ & $(i,a,j)$ & $2$ & $3$ \\
$(d,d)$ & $(k,d,k)$ & $1$ & $3$ \\
\bottomrule
\end{tabular}
\end{center}
Indeed, an endpoint labeled $b$ or $e$ forces its adjacent internal
vertex to use $i$ or $j$, respectively, at cost one. Whenever $s_r$
or $s'_r$ uses $k$, the middle vertex $t_r$ must use $d$ at cost one.
If neither uses $k$, both cost one. This gives the indicated lower
bounds, attained by the listed internal labels.

The pair $(b,e)$ is forbidden on each source-edge path because $b$
and $e$ have no common neighbor. The other three pairs extend via
$i$ or $j$ at cost zero. Thus, given a homomorphism using only listed
labels, the set $C=\{x_r:f(u_r)=d\text{ or }f(v_r)=d\}$ is a vertex
cover. The vertex paths cost at least $2n+|C|$ in total. Conversely,
given a cover $C$, use endpoint labels $(d,d)$ on $C$ and $(b,e)$
off $C$, extending each path as above to obtain cost $2n+|C|$. The
cover $V(G)$ gives cost $3n$, so an optimum uses only listed labels
and $\operatorname{OPT}(G')=2n+\tau(G)$.

\paragraph{Hardness factors.}
For arbitrarily small fixed $\varepsilon>0$, it is \textbf{NP}-hard
to distinguish $\tau(G)\le(1/\sqrt{2}+\varepsilon)n$ from
$\tau(G)\ge(1-\varepsilon)n$~\cite{KhotMS17,KMSGrassmannExpansion}.
Under the Unique Games Conjecture the same gap holds with YES bound
$(1/2+\varepsilon)n$~\cite[Section~4]{khot-vertex-cover}.
For an identity $\operatorname{OPT}(G')=Ln+\tau(G)$ and a YES bound
$(\sigma+\varepsilon)n$, the ratio of NO to YES thresholds is
\[
  \frac{L+1-\varepsilon}{L+\sigma+\varepsilon}.
\]
With $L=1$, the two limits as $\varepsilon\to0$ are
$2/(1+1/\sqrt{2})=1.17157\ldots$ and $4/3$.
With $L=2$, they are $3/(2+1/\sqrt{2})=1.108194\ldots$ and $1.2$.
In each case we choose $\varepsilon>0$ small enough that the ratio
is strictly greater than the claimed factor. For the mixed-loop
two-vertex target the identity has $L=0$, giving the larger limits
$\sqrt{2}$ and $2$. This proves the stated bounds for the selected
component and hence for $H$. When $H$ is reflexive, the same proof
also gives the stronger factors $1.108$ and $1.199$, respectively.
\end{proof}

\bibliographystyle{siamplain}
\bibliography{references.bib}

\end{document}